\PassOptionsToPackage{table}{xcolor}
\documentclass[sigconf]{acmart}
\AtBeginDocument{%
  }

\copyrightyear{2027}
\acmYear{2027}
\setcopyright{cc}
\setcctype{by}
\acmConference[CHI '27]{Proceedings of the 2027 CHI Conference on Human Factors in Computing Systems}{May 10--14, 2027}{Pittsburgh, PA, USA}
\acmBooktitle{Proceedings of the 2027 CHI Conference on Human Factors in Computing Systems (CHI '27), May 10--14, 2027, Pittsburgh, PA, USA}
\acmDOI{10.1145/3856830.3875681}
\acmISBN{979-8-4007-3071-9/2027/05}

\usepackage{pgfplots}
\usepackage{tikz}
\usetikzlibrary{shapes.geometric, arrows.meta, positioning}

\usepackage{booktabs}
\usepackage{multirow}
\usepackage{array}
\usepackage{tabularx}
\usepackage{graphicx}
\usepackage{xcolor}

\usepackage{pifont}

\definecolor{markgreen}{HTML}{15803D}
\definecolor{markred}{HTML}{B91C1C}

\definecolor{oursrow}{HTML}{E0F2FE}
\definecolor{headergray}{gray}{0.92}
\definecolor{rowgray}{gray}{0.97}
\definecolor{tblheader}{HTML}{E2E8F0}
\definecolor{tblrow}{HTML}{F8FAFC}
\definecolor{tblblue}{HTML}{DBEAFE}
\definecolor{textdark}{HTML}{1E293B}

\definecolor{slate}{HTML}{475569}
\definecolor{cerulean}{HTML}{0284C7}

\renewcommand{\arraystretch}{1.08}

\newcommand{\valManualSample}{720}
\newcommand{\valIAA}{0.85 Cohen's~\ensuremath{\kappa}}
\newcommand{\valRepeatRuns}{4}
\newcommand{\valCrawlWindow}{January 15--February 18, 2026}
\newcommand{\valBrowser}{Chromium 131}
\newcommand{\valViewport}{1366$\times$768}
\newcommand{\valLocale}{en-US}
\newcommand{\valRegion}{two US network vantage points}
\newcommand{\valConcurrency}{28}
\newcommand{\valTimeout}{35\,s}

\definecolor{tblalt}{HTML}{F8FAFC}

\definecolor{softheader}{HTML}{E2E8F0} 
\definecolor{rowtint}{HTML}{F8FAFC}    

\definecolor{hlvalid}{HTML}{DBEAFE}   
\definecolor{hlgood}{HTML}{DCFCE7}    
\definecolor{hlwarn}{HTML}{FEF3C7}    
\definecolor{hlbad}{HTML}{FEE2E2}     
\definecolor{hlrobust}{HTML}{EDE9FE}  
\definecolor{hlneutral}{HTML}{F1F5F9} 

\newcommand{\hlvalid}[1]{\cellcolor{hlvalid}\textbf{#1}}
\newcommand{\hlgood}[1]{\cellcolor{hlgood}\textbf{#1}}
\newcommand{\hlwarn}[1]{\cellcolor{hlwarn}\textbf{#1}}
\newcommand{\hlbad}[1]{\cellcolor{hlbad}\textbf{#1}}
\newcommand{\hlrobust}[1]{\cellcolor{hlrobust}\textbf{#1}}

\DeclareRobustCommand{\legendchip}[2]{%
  \begingroup
  \setlength{\fboxsep}{1.5pt}%
  \colorbox{#1}{\strut\textbf{#2}}%
  \endgroup
}

\newcommand{\valPreChoiceStabilize}{8\,s}
\newcommand{\valPostClickWait}{12\,s}
\newcommand{\valRevisitDelay}{30\,min}
\newcommand{\valMaxInteractionDepth}{4}
\newcommand{\valReqHigh}{30\%}
\newcommand{\valReqLow}{10\%}
\newcommand{\valIdentifierStability}{same value reappears after transient-token filtering}

\definecolor{apptablehead}{HTML}{E5E7EB} 
\definecolor{apptablerow}{HTML}{F9FAFB}  

\newcommand{\appendixtableheader}{\rowcolor{apptablehead}}
\newcommand{\appendixrow}{\rowcolor{apptablerow}}

\usepackage{fontawesome5}
\definecolor{markwarn}{HTML}{D97706}
\newcommand{\thd}[1]{\textbf{\sffamily #1}}
\newcommand{\uicue}[1]{\textcolor{slate}{\texttt{"#1"}}}

\usepackage{float}

\begin{document}

\title[When Privacy Controls Do Not Control]{When Privacy Controls Do Not Control: Measuring Observable Gaps Between Interface Choice and Technical Effect}

\author{Haoze Guo}
\email{hguo246@wisc.edu}
\orcid{0009-0009-5987-1832}
\affiliation{%
  \institution{University of Wisconsin - Madison}
  \city{Madison}
  \state{WI}
  \country{USA}
}

\author{Ziqi Wei}
\email{zwei232@wisc.edu}
\orcid{0009-0009-7541-8376}
\affiliation{%
  \institution{University of Wisconsin - Madison}
  \city{Madison}
  \state{WI}
  \country{USA}
}

\renewcommand{\shortauthors}{Haoze Guo and Ziqi Wei}

\begin{abstract}
Privacy interfaces are often evaluated by whether users can find, understand, and activate controls. Yet usable controls may still fail to produce client-visible effects consistent with the privacy boundary they communicate. We introduce \emph{privacy-control enforceability}, a measurement concept for evaluating whether activating a privacy control changes observable system behavior. We operationalize it through a before/after/revisit audit connecting interaction events to network requests, client-side state, identifier persistence, timing, and revisit continuity. In a Tranco-seeded audit, only 15.1\% of 4,861 successfully evaluated controls show full observable enforcement, while 64.6\% show partial enforcement. We analyze unresolved controls separately rather than treating them as cases of non-enforcement. We also identify recurring interface--effect breakdowns including pre-choice activity, delayed enforcement, partial subsystem coverage, residual state persistence, and revisit continuity. These findings motivate evaluating privacy controls as accountable interaction points whose client-visible effects should be observable, timely, and verifiable.
\end{abstract}

\ccsdesc[500]{Security and privacy~Privacy protections}
\ccsdesc[300]{Security and privacy~Usability in security and privacy}
\ccsdesc[300]{Human-centered computing~Empirical studies in HCI}
\ccsdesc[100]{Security and privacy~Web application security}

\keywords{Privacy Controls, Usable Privacy, Web Measurement, Privacy Enforcement, Consent Interfaces}

\begin{teaserfigure}
\centering
  \includegraphics[width=\textwidth]{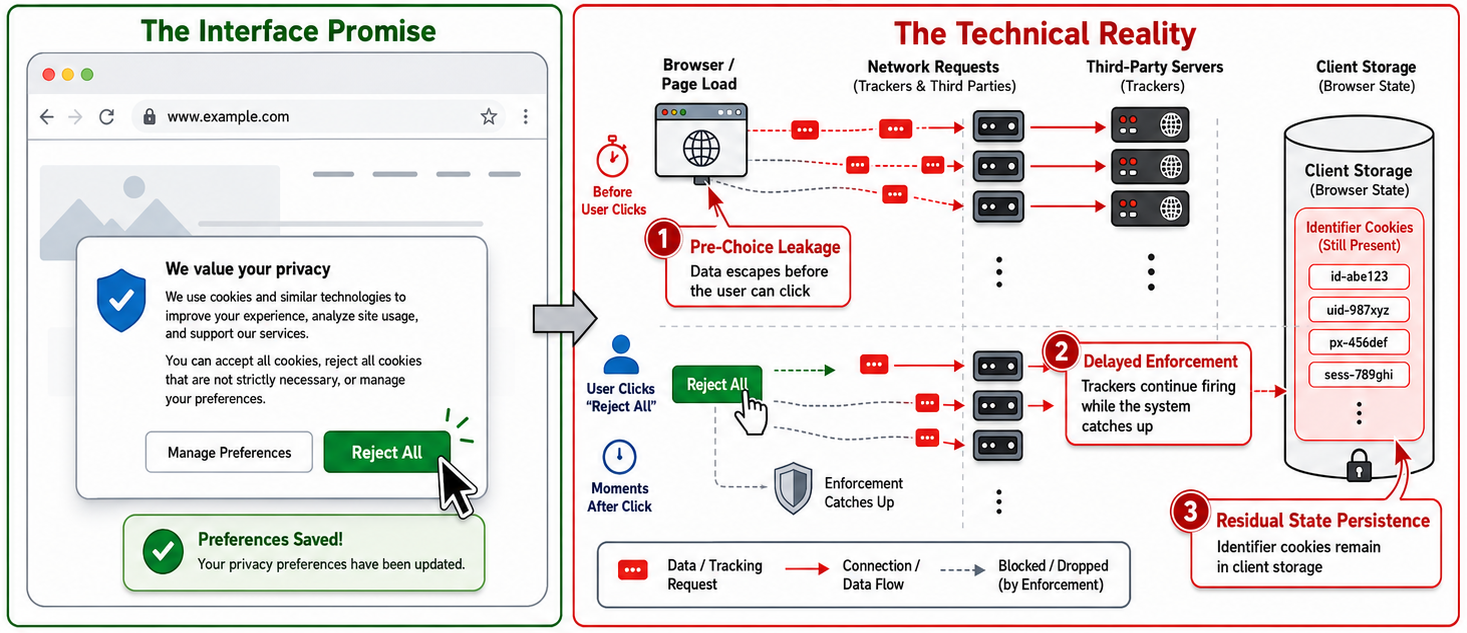}
    \caption{%
    When Privacy Controls Do Not Control. Users often rely on privacy interfaces to establish clear boundaries, for example by rejecting tracking or saving privacy preferences. However, our technical audit shows that these interface promises often diverge from browser and network behavior: data can leak before users make a choice, trackers can continue firing after interaction, and identifiers can persist in client storage.
    }
    \Description{A two-panel diagram contrasts the interface promise with the technical reality of privacy controls. The left panel shows a user selecting "Reject All" on a cookie consent interface and receiving a "Preferences Saved" confirmation. The right panel illustrates three discrepancies: tracking requests reach third-party servers before the user can make a choice, trackers continue firing after rejection while enforcement catches up, and identifier cookies remain in client-side storage despite the user's selection.}
  \label{fig:teaser}
\end{teaserfigure}

\maketitle

\section{Introduction}

Privacy controls are among the most visible ways that online services ask users to manage data collection, tracking, personalization, and sharing. Cookie banners, advertising preference panels, account privacy dashboards, opt-out settings, and reset controls all present privacy as something users can act on through an interface. Usable-privacy research has shown that locating and exercising such choices can be difficult, particularly when controls are embedded in complex settings or privacy policies~\cite{leon2012johnnyoptout,habib2019deletionoptout,habib2020scavengerhunt,im2023lessismore}.

Yet the meaningful effect of a privacy control is rarely visible in the interface itself. After a user clicks ``reject all,'' disables personalization, or resets a privacy setting, they cannot directly inspect how the relevant client-visible system behavior unfolds through network requests, third-party scripts, client-side storage, identifiers, and continuity mechanisms observable on later visits. A control may therefore be visible, understandable, and easy to activate while still failing to produce technical effects consistent with the privacy boundary it appears to communicate.

Privacy controls invite users to rely on a represented boundary around tracking, personalization, sharing, or continuity. Interface cues shape how people understand opaque system behavior~\cite{guo2026feedtaxonomy}. When downstream effects diverge from that boundary, the problem is not merely technical: the interface has represented a choice whose effects are incomplete, delayed, or unverifiable. Enforceability is therefore a question of interface accountability: whether client-visible behavior supports the communicated boundary, consistent with calls to make information practices inspectable~\cite{weitzner2008accountability}.

This gap between interface choice and observable technical enforcement motivates the central question of this paper: when does a privacy control produce client-visible effects consistent with the boundary it represents? We introduce \emph{privacy-control enforceability} as a measurement concept for evaluating whether activating a user-facing privacy control produces observable system changes consistent with the boundary communicated by the interface. Throughout, we use enforcement in an observable sense: whether client-visible requests, state, timing, and revisit behavior change in ways consistent with the represented boundary. Our goal is not to determine legal compliance, infer all uses of data on the backend, or evaluate downstream processing that services do not disclose.

Our work builds on research documenting persistent web tracking and browser-observable data flows~\cite{acar2014webneverforgets,englehardt2016onlinetracking}, audits of consent and opt-out mechanisms~\cite{matte2020cookierespectchoice,bui2022optouts,bouhoula2024largescale,kancherla2025revocation}, and HCI research on the usability of privacy controls~\cite{leon2012johnnyoptout,habib2020scavengerhunt,im2023lessismore}. These studies establish both the difficulty of exercising privacy choices and the possibility that technical behavior diverges from those choices. Our contribution is a boundary-sensitive framework for evaluating observable technical effects across heterogeneous user-facing controls.

In this paper, we study privacy-control enforceability through a scalable before/after/revisit audit of user-facing web privacy controls. Our framework detects candidate privacy controls, interacts with them using a bounded activation strategy, and measures resulting changes in client-visible behavior, including network requests, client-side state, identifier persistence, timing, and revisit continuity. Rather than treating enforceability as a conceptual relabeling of prior compliance work, we operationalize it as an observable interface-to-system property and evaluate it across a large sample of websites drawn from the Tranco ranking.

Among controls that could be reliably activated and evaluated, partial observable enforcement is the dominant outcome. Many controls reduce selected activity or update the visible interface state while tracking-relevant requests, persistent identifiers, delayed effects, or revisit continuity remain observable. We further find recurring observable breakdowns across control classes and detected consent-infrastructure deployments.

We organize the study around four research questions:

\begin{itemize}
    \item \textbf{RQ1: How can privacy-control enforceability be operationalized at scale?}
    We define observable criteria that connect user-facing privacy controls to downstream network, state, timing, and revisit behavior.

    \item \textbf{RQ2: What technical effects do privacy controls produce after activation?}
    We measure whether activation reduces tracking-relevant requests, identifier-bearing artifacts, storage persistence, and continuity-supporting behavior.

    \item \textbf{RQ3: What recurring observable patterns characterize partial or non-enforcement?}
    We analyze patterns including pre-choice activity, delayed enforcement, partial subsystem coverage, residual state persistence, and interface--effect mismatch, interpreting each pattern in relation to the privacy boundary communicated by that control.

    \item \textbf{RQ4: What do enforceability failures imply for privacy-interface design?}
    We derive implications for designing usable, technically accountable privacy controls whose effects are timely and verifiable.
\end{itemize}

The unit of analysis in our work is not the presence of tracking, the legality of a consent interface, or the usability of a settings flow in isolation, but the observable transition from a user-facing privacy choice to downstream client-visible behavior. This interface-to-effect transition allows us to evaluate privacy controls as accountable interaction points rather than as static notices, isolated preferences, or background tracking mechanisms.

In answering these questions, we contribute a framework for evaluating privacy controls as observable interface-to-system commitments, a scalable before/after/revisit audit method for measuring their client-visible effects, and empirical evidence that partial enforcement dominates among controls that could be reliably activated and evaluated in our measured setting.
\section{Related Work}

Prior work has examined privacy interfaces from several complementary perspectives: usable privacy and notice design, consent-interface choice architecture, tracking and compliance measurement, and web-measurement reproducibility. We situate our work across these areas and focus on how user-facing privacy actions correspond to observable system behavior.

\subsection{Usable Privacy, Notice, and Privacy Choice}

HCI and usable-privacy research has long shown that privacy choice depends on presentation, attention, and users' ability to understand downstream consequences~\cite{ackerman1999privacyecommerce,iachello2007enduserprivacy,acquisti2015privacyhumanbehavior,cranor2012necessary,solove2013privacyselfmanagement}. Contextual-integrity work further emphasizes that privacy expectations depend on actors, purposes, and information flows~\cite{nissenbaum2004contextualintegrity,nissenbaum2010privacyincontext}. These perspectives motivate our focus on the privacy boundary a control communicates to the person making the choice.

Research on privacy notices has explored standardized nutrition-label formats, comparative presentations, and interactive visual designs for communicating data practices~\cite{kelley2009nutritionlabel,kelley2010standardizing,mcdonald2009comparative,reinhardt2021visualprivacy}. Subsequent research on app privacy labels has examined how these disclosures communicate collection practices and how their presentation affects interpretability~\cite{zhang2022ioslabels,li2022appstorelabels,zhang2024expandablegrid}. However, making privacy information understandable does not necessarily make the associated choices easy to exercise. Habib et al.~\cite{habib2020scavengerhunt} studied 24 participants performing opt-out and deletion tasks across nine websites, identifying difficulties in locating relevant settings, interpreting instructions, and completing privacy requests. Their findings illustrate how privacy-choice mechanisms may remain difficult to exercise even when their existence is documented.

Related research on behavioral-advertising opt-outs, cookie-consent interactions, and privacy settings similarly identifies barriers to discoverability and effective interaction~\cite{leon2012johnnyoptout,feng2021designspace,im2023lessismore,masood2025usability}. Schaub et al.~\cite{schaub2015designspace} further develop a design space for effective privacy notices, while browser-oriented research examines how users can understand and manage potentially intrusive practices~\cite{smullen2021browserpips}. Together, these studies establish the importance of making privacy choices understandable and actionable. Our work extends the evaluation beyond successful interaction by examining whether activation produces observable technical consequences consistent with the represented privacy boundary.

\subsection{Consent Interfaces, Dark Patterns, and Choice Architecture}

A related body of HCI work examines how interface design shapes privacy and consent decisions. Studies of dark patterns and manipulative interface design show that choices are not presented neutrally: visual hierarchy, defaults, wording, friction, interaction flow, and modality can all steer users toward outcomes that may not reflect their preferences~\cite{gray2018darkpatterns,mathur2019darkpatterns,narayanan2020darkpatterns,luguri2021darkpatterns,gunawan2021comparative,gray2024ontology}. In privacy and consent settings, this concern is especially salient because the interface is often the primary site where users encounter, interpret, and exercise privacy choice. Prior work has shown that cookie banners and consent dialogs can use design patterns that affect users' present and future decisions, complicating the assumption that the mere presence of a choice is enough to support meaningful consent~\cite{nouwens2020darkpatterns,gray2021darkpatternslegal,habib2022okaywhatever,bielova2024designpatterns,gerber2023nudges}. Field investigations of GDPR consent notices and analyses of online news consent interfaces further document how defaults, interaction friction, and design choices shape opportunities for meaningful consent~\cite{utz2019uninformed,soe2020circumvention}.

This literature examines how interface design shapes whether privacy-reducing choices are discoverable, understandable, and practically actionable. Our audit examines the subsequent interaction-to-effect transition: whether a successfully activated choice produces client-visible behavior consistent with its represented boundary. These stages are related because interface wording and interaction flow inform the coded boundary, while choice architecture affects whether a control can be reached and evaluated. We do not independently classify dark patterns or infer deceptive design intent from observable enforcement discrepancies.

\subsection{Web Tracking, Consent, and Privacy-Control Compliance}

A substantial body of work has shown that online tracking is pervasive, technically adaptive, and difficult for users to observe or avoid. Early work examined the relationship between third-party web tracking, technical architectures, and privacy policy, while also proposing mechanisms for detecting and limiting tracking~\cite{mayer2012thirdparty,roesner2012thirdparty}. Subsequent work demonstrated that tracking can persist through increasingly resilient mechanisms, including stateful identifiers that survive basic user cleanup attempts~\cite{acar2014webneverforgets}. Large-scale and historical measurement studies characterized the prevalence, concentration, and evolution of tracking infrastructure~\cite{lerner2016internetjones,englehardt2016onlinetracking,binns2018trackerpower}. More recent systems have broadened browser coverage and revealed server-side tracking mechanisms that are harder to observe using conventional measurements taken on the client side~\cite{cassel2022omnicrawl,fouad2024serverside}.

Several studies have already compared privacy choices with technical behavior. Early GDPR-era audits documented changes in cookie notices, consent-management adoption, and tracking practices, while also identifying gaps between interface availability and effective privacy choice~\cite{degeling2019wevalue,trevisan2019eucookielaw,hils2020cmp}. Kretschmer et al.~\cite{kretschmer2021gdprimpact} examined changes in web privacy practices following GDPR implementation, while Sanchez-Rola et al.~\cite{sanchezrola2019optout} demonstrated limitations in practical cookie opt-out mechanisms. Matte et al.~\cite{matte2020cookierespectchoice} audited consent recorded by cookie banners using the IAB Transparency and Consent Framework (TCF). They identified 141 websites registering positive consent before a choice and 27 storing positive consent despite an explicit opt-out. Their findings demonstrate discrepancies between user interaction and recorded consent state.

Bui et al.~\cite{bui2022optouts} developed OptOutCheck to compare tracker-specific opt-out commitments in privacy policies with data flows observed after users opted out. Across approximately 2,900 popular trackers, they identified 165 offering opt-out choices and found 11 with behavior inconsistent with their stated policies. This work is closely related to our interface-to-effect framing but focuses on tracker-level policy commitments rather than the range of privacy controls that websites present to their users.

CookieEnforcer~\cite{khandelwal2023cookieenforcement} automates the detection of cookie notices and generates interaction sequences to disable non-essential cookies. Its primary contribution concerns making privacy-reducing actions executable with less user effort. Bouhoula et al.~\cite{bouhoula2024largescale} extend automated auditing to approximately 97,000 websites popular in the EU, navigating cookie notices, interpreting declared processing purposes, and comparing them with observed cookie use. They report that 65.4\% of websites offering rejection options likely continue data collection after negative consent. This is particularly close to our work because it also connects interface interpretation with post-choice technical observation.

Kancherla et al.~\cite{kancherla2025revocation} specifically examine consent revocation, including interface accessibility, stored consent, communication to third parties, and remaining cookies. They report that 57.5\% of examined websites retained cookies after revocation. Research on Global Privacy Control (GPC) provides another relevant perspective: Zimmeck et al.~\cite{zimmeck2023gpc} examined its usability and enforceability, while Hausladen et al.~\cite{hausladen2025gpc} conducted a longitudinal, large-scale assessment of website responses to GPC opt-out signals. These studies demonstrate that observable privacy-choice enforcement also matters for browser-mediated signals, not only for explicit cookie-banner interactions. Collectively, these studies demonstrate that discrepancies between privacy choices and technical behavior are not new. Our framework instead emphasizes comparison across multiple control classes, explicit boundary-sensitive classification, and the combination of request, state, timing, and revisit evidence.

Our contribution is a control-centered framework that maps the privacy boundary communicated by heterogeneous interfaces to class-specific, observable expectations. We combine request, state, timing, and revisit evidence in a common classification scheme that distinguishes whether the effects visible to the client are absent, partial, or apparently complete.

\subsection{Measurement Methodology and Auditing}

Our work also relates to research on how to conduct reliable web measurement. Systems such as OpenWPM enabled more systematic and reproducible auditing of privacy-relevant web behavior~\cite{englehardt2015openwpm}, while later frameworks such as OmniCrawl broadened experimental realism and browser support~\cite{cassel2022omnicrawl}. Other work has emphasized that web measurement results can be sensitive to experimental conditions, timing, and environment differences, raising important questions about reproducibility and replicability~\cite{demir2022reproducibility}. Related measurement studies have examined privacy-policy evolution, consent-management deployment, user interactions with CMPs, and tracking practices that are not fully exposed by conventional browser instrumentation~\cite{jha2022privacypolicies,linden2020gdprlandscape,jha2025cmps,fouad2024serverside}. Together, these studies reinforce the importance of clearly specifying crawl configuration, observation windows, and the limits of client-visible evidence.

These measurement systems demonstrate the importance of controlled browser state, reproducible interactions, and explicit observation windows. Our paired baseline, activated, and revisit design applies those principles to the boundary communicated by a particular privacy action, while accounting for the limits of what we can infer from evidence visible to the client.

\begin{table*}[t]
\caption{Relationship to closely related privacy audits.}
\label{tab:comparison-prior}
\centering
\small
\setlength{\tabcolsep}{5pt}
\renewcommand{\arraystretch}{1.13}
\begin{tabularx}{\textwidth}{p{3.1cm}X X}
\toprule
\textbf{Prior study} & \textbf{Primary evaluation focus} & \textbf{Relationship to this work} \\
\midrule
Matte et al.~\cite{matte2020cookierespectchoice} & Consent recorded by TCF banners relative to users' choices. & We assess class-specific client-visible effects beyond consent-state representation. \\
Bui et al.~\cite{bui2022optouts} & Tracker opt-out mechanisms and their observable effects. & We compare heterogeneous site-facing control classes using request, state, timing, and revisit evidence. \\
CookieEnforcer~\cite{khandelwal2023cookieenforcement} & Automated discovery and execution of cookie-rejection actions. & We evaluate observable technical consequences following interaction rather than primarily automating the interaction. \\
Bouhoula et al.~\cite{bouhoula2024largescale} & Automated cookie-notice interaction, declared-purpose interpretation, and cookie-compliance measurement across approximately 97,000 websites. & We broaden the control classes and jointly analyze requests, identifiers, timing, and revisit continuity under class-specific observable boundaries. \\
Kancherla et al.~\cite{kancherla2025revocation} & Consent revocation interfaces, state communication, and cookie behavior. & We evaluate revocation alongside cookie opt-out and personalization under a shared boundary-sensitive framework. \\
\bottomrule
\end{tabularx}
\end{table*}

Table~\ref{tab:comparison-prior} summarizes where our approach overlaps with earlier audits and where its control-centered measurement scope differs.
\section{Privacy-Control Enforceability}

User-facing privacy controls are commonly presented as mechanisms through which users can limit tracking, personalization, retention, or sharing. Yet the presence of a control does not by itself show that the underlying system enforces the boundary the interface communicates. We define \emph{privacy-control enforceability} as an interface-to-system property: whether activating a privacy control produces observable technical effects consistent with the privacy boundary represented by the interface.

Privacy controls commonly appear as cookie banners and consent panels, privacy dashboards, and reset or revocation mechanisms. These interfaces differ in the privacy-reducing actions they offer and in the technical effects that can reasonably be expected after activation. Table~\ref{tab:control_overview} summarizes the three classes of privacy controls we use in our analysis.

\begin{table*}[t]
\caption{Privacy-control classes and observable expectations.}
\label{tab:control_overview}
\centering
\small
\setlength{\tabcolsep}{5pt}
\renewcommand{\arraystretch}{1.13}
\begin{tabularx}{\textwidth}{p{3.0cm}X X}
\toprule
\textbf{Control class} & \textbf{Typical user action} & \textbf{Boundary-relevant evidence} \\
\midrule
Cookie rejection / opt-out & Reject optional cookies, disable tracking categories, or exercise an applicable opt-out. & Requests, identifiers, and storage associated with governed purposes. \\
Revocation / reset & Withdraw prior consent or reset privacy-related state. & Removal, rotation, or continued reuse of previously established continuity-supporting state. \\
Dashboard / personalization & Disable advertising, analytics, or personalization through a settings panel. & Requests, identifiers, and storage associated with disabled purposes. \\
\bottomrule
\end{tabularx}
\end{table*}

\subsection{Privacy Controls as Interface Commitments}

We use \emph{privacy control} to refer to a user-facing interface element offering a privacy-reducing action. The classes in Table~\ref{tab:control_overview} organize the analysis, while each control's explicit language and revealed interaction flow determine its narrower claimed boundary.

We define a \emph{claimed privacy boundary} as the reduction in data collection, retention, linkage, sharing, or downstream use communicated by the control's interface language, placement, and interaction flow. This framing is informed by contextual-integrity accounts of privacy, which emphasize that privacy expectations depend on information flows among actors, purposes, and contexts~\cite{nissenbaum2004contextualintegrity,nissenbaum2010privacyincontext}, as well as usable-privacy work showing that users often struggle to interpret privacy terminology, tracking practices, and privacy tools~\cite{ur2012smartcreepy,tang2021definingprivacy,story2021awareness}. Our focus is not whether a service satisfies a particular legal standard, but whether observable system behavior after activation is consistent with the privacy boundary the interface appears to promise when a user activates the control.

To make this comparison reproducible, we map detected controls into a small number of classes using a conservative coding guide. Cookie-banner rejection and opt-out controls are evaluated against expectations of reduced tracking-relevant activity and continuity identifiers. Revocation and reset controls are evaluated against expectations of weakened or severed continuity state. Dashboard- and personalization-oriented controls are evaluated against expectations of reduced personalization- or advertising-supporting behavior. Generic phrases such as ``manage settings'' or ``customize'' are not treated as privacy-reducing unless the revealed interface exposes a specific opt-out, rejection, disabling, or reset action. When wording remains ambiguous, we assign the narrowest defensible boundary or exclude the control from boundary-sensitive analysis. Appendix~\ref{app:semantic_coding} provides the full coding guide, including the rules we use to resolve borderline cases.

\subsection{Observable Enforceability and Construct Assumptions}

We distinguish privacy-control enforceability as a conceptual property from observable interface-to-effect alignment as its measurement operationalization. According to established accounts of construct validity, observable indicators require explicit assumptions connecting them to the underlying property of interest~\cite{jacobs2021measurement,cronbach1955construct}. Our audit therefore measures whether client-visible evidence supports the boundary communicated by a control, not whether every aspect of privacy enforcement has been verified.

Three assumptions guide this operationalization. First, the coded boundary determines which technical behavior is relevant; continued third-party activity is not a contradiction unless it falls within that boundary. Second, persistent identifiers or requests constitute stronger contradiction evidence when their purpose, stability, or revisit behavior supports the continuity or collection mechanism the control purports to limit. Third, the absence of observable contradictions provides only bounded evidence: an \emph{enforcing} label means that class-relevant improvement was observed without a detected material contradiction in the measured client-visible traces, not that backend processing or legal compliance was verified.

We consequently separate semantic boundary assignment from technical outcome classification, treat ambiguous signals conservatively, and distinguish measurement reliability from construct validity. The operational rules appear in Section~\ref{sec:enforceability_classification}.

\subsection{Measurement Scope and Observable Failures}

We study ordinary privacy-interface use: a user activates a control, and the first-party service or embedded third parties may continue privacy-relevant behavior after that action. Our audit is based on observable client-side behavior rather than privileged access to service internals. We therefore do not claim to infer all backend processing, undisclosed data use, or legal compliance. Instead, we evaluate whether the behaviors visible to a well-instrumented client are consistent with the claimed boundary.

Observable evidence is asymmetric. A boundary-relevant request or identifier that persists after activation may contradict the represented privacy choice, particularly when aligned with repeated activity or revisit continuity. However, operational requests, consent records, and unrelated identifiers do not constitute contradictions by themselves. Conversely, the absence of detectable contradictions does not establish that all backend processing has ceased. We therefore interpret our labels as bounded assessments of client-visible alignment.

We organize later results around five observable signatures. \emph{\textbf{Pre-choice activity}} captures privacy-relevant data transmission before meaningful control activation; it constitutes a boundary contradiction only when the control communicates a corresponding pre-choice expectation. \emph{\textbf{Delayed enforcement}} occurs when the control eventually changes behavior, but only after relevant identifiers, storage, or requests have already been established. \emph{\textbf{Partial subsystem coverage}} occurs when one component changes while other tracking-relevant pathways remain active. \emph{\textbf{Residual state persistence}} occurs when cookies, storage entries, or other client-visible identifiers remain stable enough to support continuity. \emph{\textbf{Interface--effect mismatch}} occurs when interface language represents a broader privacy boundary than the system visibly enforces.
\section{Methodology}
\label{sec:methodology}

We measure whether activating a privacy control produces client-visible behavior consistent with its represented privacy boundary. The pipeline constructs a crawl population, detects and activates controls, records baseline/activation/revisit traces, validates decisions, and assigns enforcement labels.

\subsection{Dataset and Crawl Scope}

\subsubsection{Seed Selection}

We seed measurements from the Tranco ranking~\cite{lepochat2019tranco}, a research-oriented top-sites list designed to improve ranking stability and resistance to manipulation, and resolve landing pages under a standardized client configuration. We retain pages that successfully load and expose an interactable document context, then scan for interfaces associated with cookie choices, tracking preferences, privacy settings, or revocation flows. We exclude from the enforceability analysis any page on which the crawler detects no privacy controls.

Measurements were conducted during \valCrawlWindow{} using \valBrowser{}, a fixed \valViewport{} viewport, the \valLocale{} locale, and \valRegion{}. To reduce timing artifacts while preserving scale, we used bounded concurrency (\valConcurrency{}) and per-page timeouts of \valTimeout{}. Unless otherwise noted, we used paired baseline and activated runs to measure each page on which the crawler successfully interacted with a control. We used \valRepeatRuns{} repeated measurements for robustness analysis on the validation subset described below.

\subsubsection{Crawl Outcomes}

\begin{figure}[htb]
    \centering
    \begin{tikzpicture}[
        node distance=0.6cm and 0cm,
        box/.style={draw=textdark, thick, rounded corners=2pt, fill=tblrow, align=center, font=\small\sffamily, minimum width=6.5cm, inner sep=6pt},
        arrow/.style={-{Stealth[scale=1.2]}, thick, textdark}
    ]
    
    \node[box] (n1) {\textbf{Tranco Seed Domains} \\ $n = 10,000$};
    \node[box, below=of n1] (n2) {\textbf{Reachable Landing Pages} \\ $n = 9,214$};
    \node[box, below=of n2] (n3) {\textbf{Detectable Privacy Controls} \\ $n = 6,102$};
    \node[box, below=of n3] (n4) {\textbf{Successful Control Interactions} \\ $n = 4,861$};
    \node[box, below=of n4] (n5) {\textbf{Revisit Measurements} \\ $n = 4,032$};
    
    \draw[arrow] (n1) -- (n2) node[midway, right, xshift=2mm, font=\footnotesize, align=left] {Filter: Load failures};
    \draw[arrow] (n2) -- (n3) node[midway, right, xshift=2mm, font=\footnotesize, align=left] {Filter: No UI elements \\ or provider signatures};
    \draw[arrow] (n3) -- (n4) node[midway, right, xshift=2mm, font=\footnotesize, align=left] {Filter: Interaction timeouts \\ or unstable DOM state};
    \draw[arrow] (n4) -- (n5) node[midway, right, xshift=2mm, font=\footnotesize, align=left] {Filter: Revisit unsupported};

    \end{tikzpicture}
    \Description{A vertical flowchart shows attrition in the crawl pipeline. It starts with 10,000 Tranco seed domains and progresses through 9,214 reachable pages, 6,102 detectable controls, and 4,861 successful interactions to 4,032 revisit measurements.}
    \caption{Overview of the automated privacy-control auditing pipeline and crawl scale. The progressive filtering isolates reliable interfaces from unreachable or unresolvable targets.}
    \label{fig:audit_pipeline_funnel}
\end{figure}
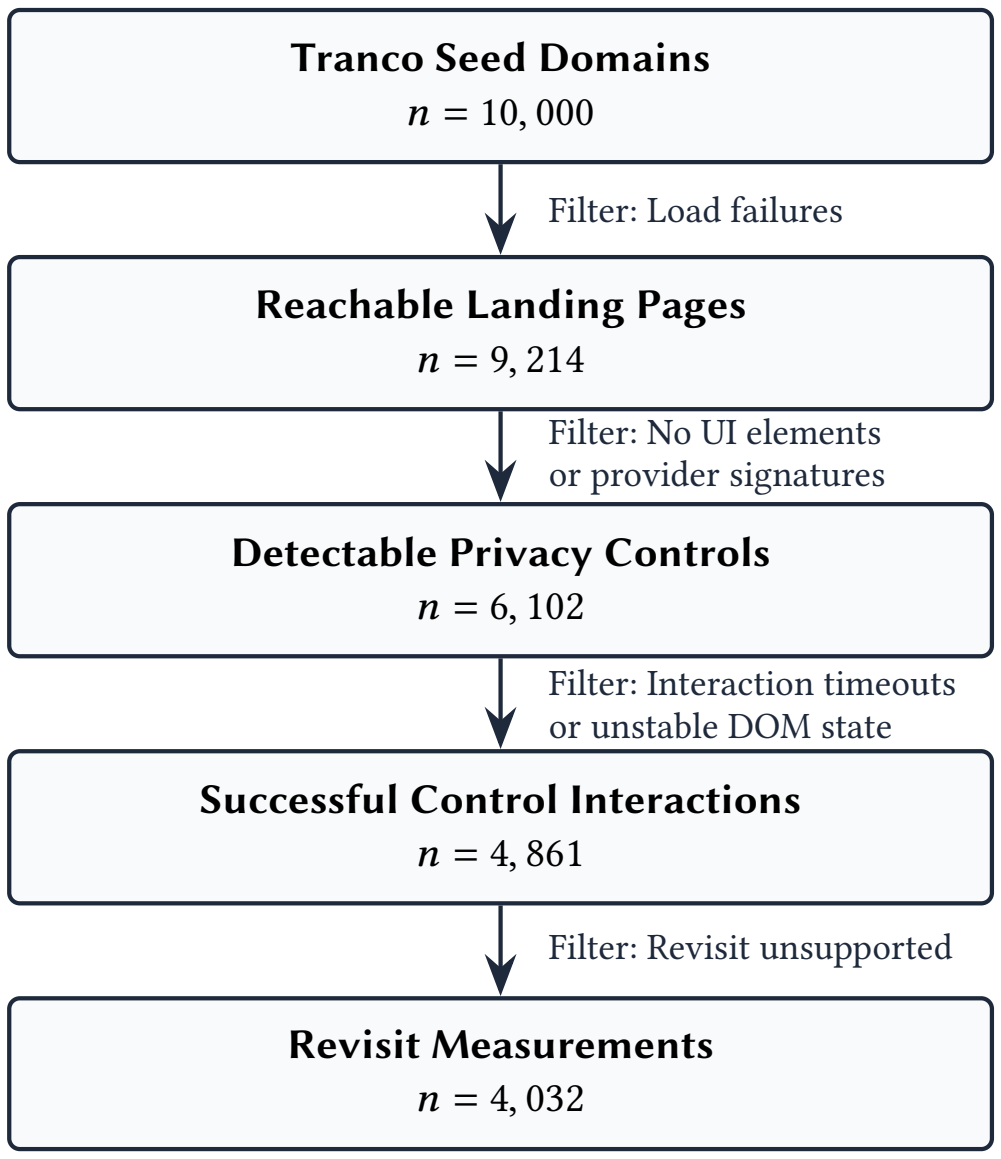

Figure~\ref{fig:audit_pipeline_funnel} summarizes attrition from the Tranco seed through reachability, control detection, successful interaction, and revisit measurement.

\begin{figure}[t]
    \centering
    \includegraphics[width=\columnwidth]{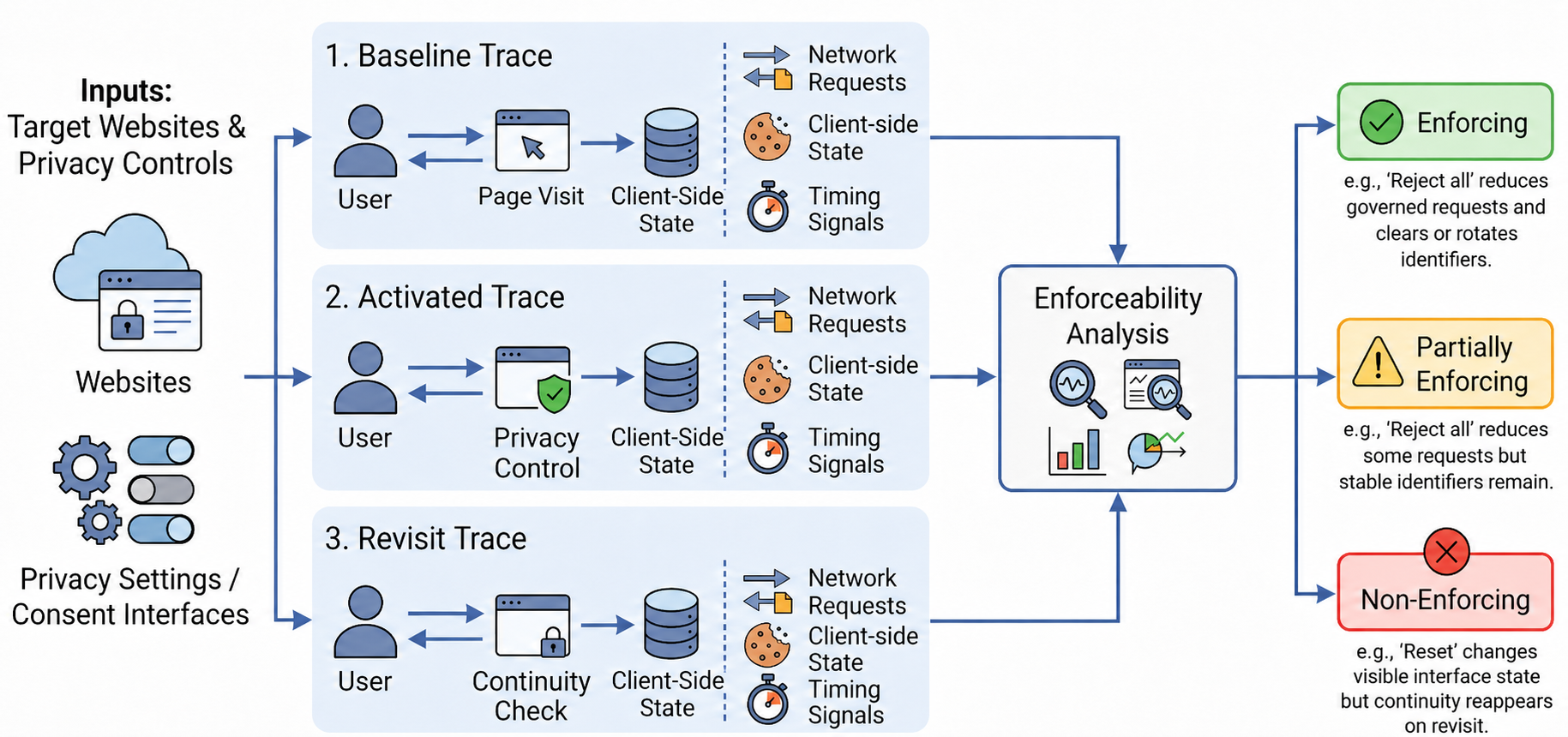}
    \caption{Automated pipeline for auditing privacy controls.}
    \Description{A left-to-right flowchart illustrates the automated privacy-control auditing pipeline. Target websites and privacy controls are examined through three traces: a baseline page visit, an activated privacy control, and a revisit to check continuity. Each trace captures network requests, client-side state, and timing signals. These observations feed into an enforceability analysis that classifies controls as enforcing, partially enforcing, or non-enforcing, with examples illustrating each outcome.}
    \label{fig:audit_workflow}
\end{figure}

\subsection{From Interface Detection to Control Activation}

\subsubsection{Control Detection}

The first challenge is detecting candidate privacy controls across heterogeneous pages. We use a hybrid strategy combining lexical matching, DOM-structure heuristics, and provider-specific signatures. Lexically, we search for text and attributes associated with common privacy actions, including \emph{reject}, \emph{opt out}, \emph{privacy}, \emph{preferences}, \emph{manage}, \emph{consent}, and \emph{settings}. We give priority to elements in overlays, modals, banners, drawers, and panels when their layout is consistent with that of a cookie notice or a privacy preference center.

We also use signatures to identify common consent management platform (CMP) implementations. These signatures include script URLs, iframe patterns, CSS classes, DOM identifiers, and characteristic button labels.

\subsubsection{Automated Interaction}

After detecting a candidate privacy control, the pipeline executes a bounded interaction strategy approximating a user attempting to reduce tracking or related privacy-relevant behavior. The policy prioritizes explicit rejection or opt-out actions when available. If the initial surface exposes only a management or preferences pathway, the crawler traverses that pathway and attempts to disable non-essential categories such as advertising, analytics, or personalization where the interface offers a clear choice between enabling and disabling a category.

Interactions are deliberately conservative. The crawler normalizes button labels, records DOM state before and after interaction, and limits preference-panel traversal to \valMaxInteractionDepth{} state transitions. It also records visible acknowledgement signals such as banner dismissal, updated toggle state, or confirmation text. These cues are not treated as enforcement evidence by themselves, but they help identify interface--effect mismatch. Ambiguous cases, including incomplete preference panels and conflicting post-click states, are excluded from the set of successful interactions and labeled unresolved.

For each successful interaction, we also code the privacy boundary communicated by the control before assigning any enforcement label. For example, ``Reject all'' is coded as a cookie opt-out or rejection boundary, not as a promise that all third-party requests will disappear; ``Do not sell or share'' is coded as a sale/sharing- or advertising-related opt-out; and generic ``Manage preferences'' links receive a boundary only when the revealed panel exposes specific disabling actions. These coding decisions determine the expected observable effect, while final labels are assigned separately from baseline, activated, and revisit traces.

\subsubsection{State Reset and Revisit Logic}

Each target is measured under paired conditions. In the \emph{baseline} condition, the page is loaded without activating the privacy control. In the \emph{activated} condition, the control is detected and interacted with prior to subsequent page activity. When supported by the target, we also include a \emph{revisit} condition to test whether continuity-related state persists after a later reload with post-activation browser state preserved.

Before each baseline and activated run, the crawler initializes a controlled browser state by clearing cookies, local storage, session storage, and other client-visible persistent state associated with the prior run. This helps reduce carryover and supports a matched before/after comparison. For revisit measurements, by contrast, we intentionally preserve the post-activation client state and reload the site after a controlled delay. This allows us to test whether identifiers, storage, or request-linked continuity remain visible even after the user has activated a privacy control intended to reduce tracking, persistence, or personalization.

\subsection{Audit Procedure and Timing Windows}

For each successful interaction, the crawler recorded three timing windows. The \emph{pre-choice window} included client-visible requests and state writes that occurred after page load but before the privacy-reducing action became meaningfully available to the crawler. This window approximates the period before a realistic user could exercise the control, rather than merely the period before the automated click. The \emph{post-choice window} began after the interaction event and included a stabilization delay to allow consent state, script callbacks, and preference propagation to take effect. During the \emph{revisit window}, the crawler reloaded the site with the post-activation state preserved, allowing the audit to test whether continuity-supporting identifiers or request-side artifacts reappeared after the control had ostensibly been applied.

Table~\ref{tab:audit_parameters} summarizes the operational parameters used to define these windows and the main sensitivity variants used in robustness checks. We surface these values because delayed enforcement and revisit continuity depend directly on timing choices. The default parameters define the headline analysis, while the sensitivity variants test whether the qualitative conclusions depend on a single stabilization delay, revisit interval, interaction-depth limit, request-reduction threshold, or identifier-stability rule.

\begin{table}[t]
\caption{Operational audit parameters used in the default analysis and sensitivity checks.}
\label{tab:audit_parameters}
\centering
\setlength{\tabcolsep}{4pt}
\renewcommand{\arraystretch}{1.12}
\begin{tabular}{p{2.9cm}p{2.0cm}p{2.8cm}}
\toprule
\rowcolor{tblheader}
\textbf{Parameter} & \textbf{Default} & \textbf{Sensitivity variants} \\
\midrule
Pre-interaction stabilization window & \cellcolor{tblrow}\textbf{\valPreChoiceStabilize{}} & Shorter / longer stabilization windows \\
Post-click stabilization wait & \cellcolor{tblrow}\textbf{\valPostClickWait{}} & Shorter / longer post-click waits \\
Revisit delay & \cellcolor{tblrow}\textbf{\valRevisitDelay{}} & Shorter / longer revisit delays where supported \\
Maximum interaction depth & \cellcolor{tblrow}\textbf{\valMaxInteractionDepth{} transitions} & Lower / higher depth bounds \\
Request-reduction breakpoints & \cellcolor{tblrow}\textbf{\valReqHigh{} / \valReqLow{}} & Conservative and liberal thresholds \\
Identifier stability criterion & \cellcolor{tblrow}\textbf{\valIdentifierStability{}} & Conservative stability and revisit-matching rule \\
\bottomrule
\end{tabular}
\end{table}

These windows capture short-term propagation and revisit continuity under a reproducible browsing configuration. The post-click delay allows asynchronous consent callbacks to complete, while the 30-minute revisit probes continuity beyond the immediate interaction. These choices do not establish long-term durability; the sensitivity analyses examine dependence on the selected timing parameters. Longer-term revisit behavior and authenticated settings remain outside the measured scope.

Requests were normalized by registrable domain (effective top-level domain plus one label, eTLD+1). Tracking relevance was assessed using three complementary evidence sources: purpose-specific provider and endpoint classification, identifier-bearing request parameters or headers, and recurrent activity corroborated by stable identifiers or revisit continuity. The taxonomy distinguishes advertising, analytics, audience measurement, consent management, and personalization. Taxonomy membership identifies potentially relevant activity but does not independently establish that a specific privacy boundary was contradicted. In particular, mixed-purpose infrastructure and consent-recording requests require additional evidence connecting the observed activity to the disabled category or continuity mechanism.

Mixed-purpose endpoints, including content delivery networks (CDNs), consent logging, and security infrastructure, were not treated as material contradictions without additional boundary-relevant evidence. Manual request-classification validation considered provider identity, request path, initiator context, parameter names, and supporting identifier or revisit evidence. Appendix~\ref{app:classification_details} documents taxonomy construction, human-reference validation, and evidence attribution, while Table~\ref{tab:evidence_ablation} evaluates how removing evidence families changes the final outcome distribution.

Identifier-bearing artifacts were detected across cookies, browser storage, URL parameters, and selected request headers. We retained values that were identity-related, remained stable, or reappeared on revisit while excluding transient anti-CSRF tokens, counters, cache busters, and values that changed on every load. Ambiguous artifacts were treated as continuity-supporting only when aligned with repeated requests, stable storage, or revisit evidence.

\subsection{Measuring Interface-to-Effect Alignment}

\subsubsection{Pipeline Validation}

We validated the pipeline on a stratified set of \valManualSample{} pages from 9,214 reachable landing pages: 480 controls with which the crawler successfully interacted, 120 unresolved cases, and 120 detector-negative pages. Detection, interaction success, semantic coding, and request/identifier classification were each checked against stage-eligible human annotations. For details on how we allocated the sample and determined eligibility for each validation task, see Appendix~\ref{app:validation_details}.

Final-label evaluation used 240 human-labeled controls: 40 enforcing, 140 partially enforcing, and 60 non-enforcing. The confusion matrix reports 212 correctly classified cases (88.3\%) and 28 adjacent-category disagreements (11.7\%), with no direct confusion between enforcing and non-enforcing. Because the subset was stratified by outcome, these results assess classification reliability rather than estimate outcome prevalence. Additional validation details and the confusion matrix appear in Appendix~\ref{app:validation_details}.

\begin{table}[t]
\caption{Manual validation checks by pipeline stage. \protect\legendchip{hlvalid}{Blue} marks manually validated reliability evidence.}
\label{tab:validation_stages}
\centering
\resizebox{\columnwidth}{!}{%
\renewcommand{\arraystretch}{1.1}
\begin{tabular}{@{} l l l r @{}}
\toprule
\sffamily\textbf{Group} & \sffamily\textbf{Stage} & \sffamily\textbf{Metric} & \sffamily\textbf{Value} \\
\midrule
\multirow{4}{*}{\textbf{Interface}}
  & Control detection & Precision / recall & \cellcolor{tblblue!55}\textbf{0.94 / 0.90} \\
  & Surface selection & Accuracy & 91.3\% \\
  & Interaction success & Validation rate & \cellcolor{tblblue!55}\textbf{87.9\%} \\
  & Boundary assignment & Agreement / IAA & \cellcolor{tblblue!55}\textbf{89.2\%; \valIAA{}} \\
\addlinespace 
\multirow{2}{*}{\textbf{Signals}}
  & Request classification & Precision / recall & 0.91 / 0.88 \\
  & Identifier classification & Precision / recall & 0.89 / 0.86 \\
\addlinespace
\textbf{Outcome}
  & Final labels & Accuracy & \cellcolor{tblblue!55}\textbf{88.3\%} \\
\bottomrule
\end{tabular}%
} 
\end{table}

The interaction-stage validation result in Table~\ref{tab:validation_stages} is distinct from the overall crawl-level interaction yield: 4,861 of 6,102 detected controls (79.7\%) were successfully interacted with and evaluated. The former reflects performance on stage-eligible validation cases, whereas the latter reflects the share of all detected controls that the crawler could successfully interact with and evaluate.

Two annotators independently coded sampled privacy boundaries using the shared coding guide and resolved disagreements through discussion. In the reported 240-case semantic assessment, 51 controls (21.3\%) required interpretation beyond direct button text, while 17 (7.1\%) lacked a stable privacy-reducing interpretation and were excluded from boundary-sensitive analysis. The final-label confusion matrix separately reports 240 eligible labeled cases. Ambiguous request and identifier evidence was downgraded unless corroborated by stable identifiers, repeated post-activation activity, or revisit continuity.

Final-label validation showed 88.3\% agreement with human labels. Residual disagreements were concentrated between adjacent categories rather than between enforcing and non-enforcing: the enforcing class achieved F1=.87, the partially enforcing class F1=.90, and the non-enforcing class F1=.85. This supports our use of three ordered labels rather than a binary working/not-working classification. The full confusion matrix appears in Appendix~\ref{app:validation_details}.

\subsubsection{Logged Signals}

The audit records five client-visible evidence families: network requests and request-side identifiers; cookies and browser storage; continuity-supporting identifier artifacts; interaction and timing events; and rendered interface cues such as banner dismissal, toggle state, or confirmation text. Request and state traces support before/after/revisit comparisons, while interaction timestamps support analyses of pre-choice and delayed enforcement. Rendered cues are retained for identifying interface--effect mismatch but are not treated as enforcement evidence by themselves.
 
\subsubsection{Outcome Metrics}

We evaluate post-activation change across four evidence families. First, request-level metrics capture changes in third-party and tracking-relevant request activity. Second, state-level metrics capture persistence or rotation of continuity-supporting cookies, storage entries, and request-side identifiers. Third, revisit metrics test whether previously observed continuity-supporting artifacts remain matchable or reappear after activation. Fourth, timing metrics capture privacy-relevant activity that occurs before meaningful choice or persists during post-choice propagation.

We treat continuity as visible on revisit when stable client-visible state or request-side identifiers remain matchable across activation and revisit. Continuity is considered severed only when relevant pre-activation artifacts are absent, replaced, or rendered unusable under the control-specific boundary. Because request activity, state persistence, timing, and revisit continuity capture related but distinct behavior, they are not collapsed into a single numeric score; instead, they supply the evidence we use to apply the ordered classification rules described below.

\subsubsection{Enforceability Classification}
\label{sec:enforceability_classification}

We use two boundary-sensitive criteria to classify each control with which the crawler has successfully interacted: \emph{class-relevant improvement} and \emph{material contradiction}. Improvement requires observable technical change relevant to the coded privacy boundary. A contradiction requires remaining behavior that conflicts with that boundary, rather than merely the presence of third-party traffic or persistent state.

\paragraph{Ordered decision rules.}
A control is labeled \emph{enforcing} when class-relevant improvement is observed and no material contradiction is detected within the measured windows. It is \emph{partially enforcing} when relevant improvement occurs but at least one material contradiction remains. It is \emph{non-enforcing} when no class-relevant technical improvement is detected. Banner dismissal, toggle changes, and confirmation text alone do not count as technical improvement.

\paragraph{Class-specific evidence.}
For cookie rejection and opt-out controls, we evaluate whether requests, identifiers, and storage associated with rejected purposes are reduced or remain active. For revocation and reset controls, we prioritize whether previously established continuity-supporting artifacts are removed, rotated, rendered unusable, or reused. For dashboard and personalization controls, the relevant evidence is limited to the categories or purposes actually disabled. Operational requests, consent records needed to preserve a choice, and unrelated state do not, on their own, constitute material contradictions of the boundary communicated by the control.

\paragraph{Pre-choice versus post-choice effects.}
Pre-choice activity is distinguished from failure to honor an activated choice. We report it as a separate timing signature; it contributes to a boundary-contradiction judgment only when the represented boundary also covers activity before meaningful choice. Otherwise, pre-choice activity is described separately rather than treated as evidence that a later opt-out was not honored.

\paragraph{Request thresholds and evidence combination.}
The 30\% and 10\% request-reduction breakpoints distinguish substantial, limited, and negligible changes within the request evidence family; they do not independently determine enforcement labels. A request reduction cannot establish full observable enforcement when stronger boundary-relevant contradictions remain. Table~\ref{tab:sensitivity} evaluates sensitivity to alternative thresholds. For controls classified as partially enforcing, severity is determined by the strongest remaining material contradiction. Mild cases exhibit limited residual effects, moderate cases retain relevant identifiers or incomplete subsystem coverage, and severe cases exhibit boundary-relevant timing failures or revisit continuity. When several contradiction types coexist, the highest applicable severity takes precedence, assigning each partially enforcing control to exactly one severity category.

Taken together, these rules address \textbf{RQ1} by operationalizing privacy-control enforceability through conservative semantic boundary coding, class-specific evidence of improvement and contradiction, and comparisons across baseline, activated, and revisit traces. Rather than reducing enforcement to request counts or visible interface acknowledgements, this framework evaluates whether the technical transition supports the particular boundary represented by each control. The resulting classifications provide a reproducible, bounded assessment of observable interface-to-effect alignment, without claiming to establish whether the backend fully enforces the boundary or whether the service complies with the law.

\subsection{Validation, Robustness, and Measurement Limits}

\subsubsection{Bot-Detection Mitigation and Failure Handling}

Large-scale web measurement is sensitive to unstable rendering, conditional interface logic, and bot-detection artifacts. To reduce these effects, the crawler uses realistic viewport and user-agent configurations, randomized interaction delays, non-headless browser execution, bounded retries, and per-domain backoff. We also limit interaction depth so that the crawler does not aggressively explore privacy interfaces in ways that ordinary users would not.

When a page cannot be reliably measured, we record the failure mode instead of forcing an enforcement label. Unresolved cases include inaccessible iframes, unstable or replaced interface states, nested preference flows, localization mismatch, login gating, ambiguous visible language, and apparent anti-automation behavior. These controls are excluded from final enforceability labels rather than counted as non-enforcing. Section~\ref{sec:unresolved_controls} characterizes unresolved controls separately to show how coverage and selection effects may shape the set of controls we evaluated.

\subsubsection{Robustness and Sensitivity Checks}

We assess robustness through repeated measurements, manual inspection, alternative thresholds for request reduction, conservative identifier heuristics, endpoint-taxonomy variants, and evidence-family ablations. These tests examine whether outcome classifications depend on particular operational assumptions or the availability of specific evidence families. We also inspect potentially misleading cases, including banner dismissals without corresponding technical changes and request reductions accompanied by persistent identifiers. The following analyses distinguish numerical sensitivity from changes that would alter the central interpretation of the findings.

\begin{table*}[t]
\caption{Sensitivity of top-line outcomes under alternate assumptions. \protect\legendchip{hlrobust}{Purple} marks the default setting, \protect\legendchip{hlwarn}{Amber} marks the continued dominance of partial enforcement, and \protect\legendchip{hlbad}{Red} marks the largest delayed or revisit-continuity rates.}
\label{tab:sensitivity}
\centering
\setlength{\tabcolsep}{4pt}
\renewcommand{\arraystretch}{1.12}
\begin{tabular}{lccccc}
\toprule
\textbf{Variant} & \textbf{Enf.} & \textbf{Partial} & \textbf{Non-enf.} & \textbf{Delayed} & \textbf{Revisit cont.} \\
\midrule
Default 
& \hlrobust{15.1\%}
& \hlwarn{\textbf{64.6\%}}
& \hlrobust{20.3\%}
& \hlrobust{41.8\%}
& \hlrobust{36.9\%} \\

Conservative request threshold 
& 13.2\% 
& \hlwarn{65.9\%} 
& 20.9\% 
& \hlbad{43.1\%} 
& \hlbad{37.6\%} \\

Liberal request threshold 
& 17.4\% 
& \hlwarn{63.9\%} 
& 18.7\% 
& 40.7\% 
& 35.8\% \\

Conservative identifier heuristic 
& 14.3\% 
& \hlwarn{64.9\%} 
& 20.8\% 
& 42.0\% 
& 35.9\% \\

Conservative taxonomy 
& 14.8\% 
& \hlwarn{64.5\%} 
& 20.7\% 
& 41.2\% 
& 36.4\% \\

Rerun subset 
& 15.6\% 
& \hlwarn{64.2\%} 
& 20.2\% 
& 40.9\% 
& 35.7\% \\
\bottomrule
\end{tabular}
\end{table*}

\begin{table}[t]
\caption{Ablation of evidence families used in final enforceability classification. Values report the resulting top-line outcome distribution when one evidence family is removed. \protect\legendchip{hlrobust}{Purple} marks the full model baseline, and \protect\legendchip{hlbad}{Red} marks settings that substantially inflate full-enforcement rates.}
\label{tab:evidence_ablation}
\centering
\setlength{\tabcolsep}{4pt}
\renewcommand{\arraystretch}{1.12}
\begin{tabular}{lccc}
\toprule
\textbf{Ablation setting} & \textbf{Enf.} & \textbf{Partial} & \textbf{Non-enf.} \\
\midrule
Full model & \hlrobust{15.1\%} & \hlrobust{64.6\%} & \hlrobust{20.3\%} \\
Without timing evidence & 19.8\% & 59.4\% & 20.8\% \\
Without revisit evidence & 21.5\% & 58.9\% & 19.6\% \\
Without identifier evidence & \hlbad{24.2\%} & 55.7\% & 20.1\% \\
Request-only classification & \hlbad{31.6\%} & 48.2\% & 20.2\% \\
\bottomrule
\end{tabular}
\end{table}

The sensitivity variants preserve the qualitative ordering of outcomes, with partial enforcement remaining dominant. Evidence-family ablations reveal a more substantial methodological effect: request-only classification increases the enforcing share from 15.1\% to 31.6\%, a difference of 16.5 percentage points. This demonstrates that request reduction alone can substantially overstate observable enforcement relative to the full multi-signal classification.

\subsubsection{Ethics and Measurement Limits}

Our audit uses ordinary page loads and bounded interactions with public privacy controls. We do not attempt to bypass authentication, defeat access controls, submit personal data, or infer private user information. The crawler records client-visible requests, storage artifacts, interface states, and timing information needed for aggregate measurement.

The main ethical and methodological limit is that observable client-side behavior is not equivalent to complete backend behavior or legal compliance. A persistent request or identifier can have multiple purposes, while server-side privacy changes may be invisible to our instrumentation. We therefore make our strongest claims only when multiple observable signals align, such as continued post-activation third-party activity, retained identifiers, and observable continuity between the initial visit and the return visit.
\section{Results}

We organize the results around two empirical questions: what client-visible technical effects follow privacy-control activation, and what recurring observable signatures characterize incomplete enforcement. Across these analyses, the dominant pattern is an incomplete effect rather than a complete absence of effect: many controls produce observable changes but leave contradictions in timing, identifier persistence, subsystem coverage, or revisit continuity.

\subsection{Coverage and Selection Effects in Unresolved Controls}
\label{sec:unresolved_controls}

Before reporting final outcomes, we separately analyze detected controls that were not assigned an enforcement label. These unresolved controls are excluded when the crawler cannot reliably activate the control, stabilize the interface state, or assign a boundary-sensitive label. This avoids conflating crawler uncertainty with site-level privacy-control failure, but the exclusion of unresolved controls can introduce selection effects into the analysis.

Out of 6,102 detected privacy controls, 4,861 were successfully interacted with and 1,241 remained unresolved. Table~\ref{tab:unresolved_characterization} shows that unresolved cases most often involved inaccessible iframes, unstable interface states, nested preference flows, and login-gated settings, suggesting that they are concentrated in technically complex, customized, or account-dependent privacy interfaces.

\begin{table}[htbp]
\caption{Observable sources of uncertainty among unresolved controls. \protect\legendchip{hlwarn}{Amber} marks the two categories with the largest numbers of unresolved controls.}
\label{tab:unresolved_characterization}
\centering
\setlength{\tabcolsep}{4pt}
\renewcommand{\arraystretch}{1.12}
\begin{tabular}{lrr}
\toprule
\textbf{Unresolved category} & \textbf{Count} & \textbf{Share} \\
\midrule
\rowcolor{hlwarn}
\textbf{Inaccessible iframe control} & \textbf{342} & \textbf{27.6\%} \\
\rowcolor{hlwarn}
\textbf{Unstable / replaced interface} & \textbf{254} & \textbf{20.5\%} \\
\textbf{Nested preference flow} & 219 & 17.6\% \\
\rowcolor{tblrow}
\textbf{Login-gated setting} & 176 & 14.2\% \\
\textbf{Ambiguous visible language} & 142 & 11.4\% \\
\rowcolor{tblrow}
\textbf{Anti-automation behavior} & 108 & 8.7\% \\
\midrule
\textbf{All unresolved controls} & \textbf{1,241} & \textbf{100.0\%} \\
\bottomrule
\end{tabular}
\end{table}

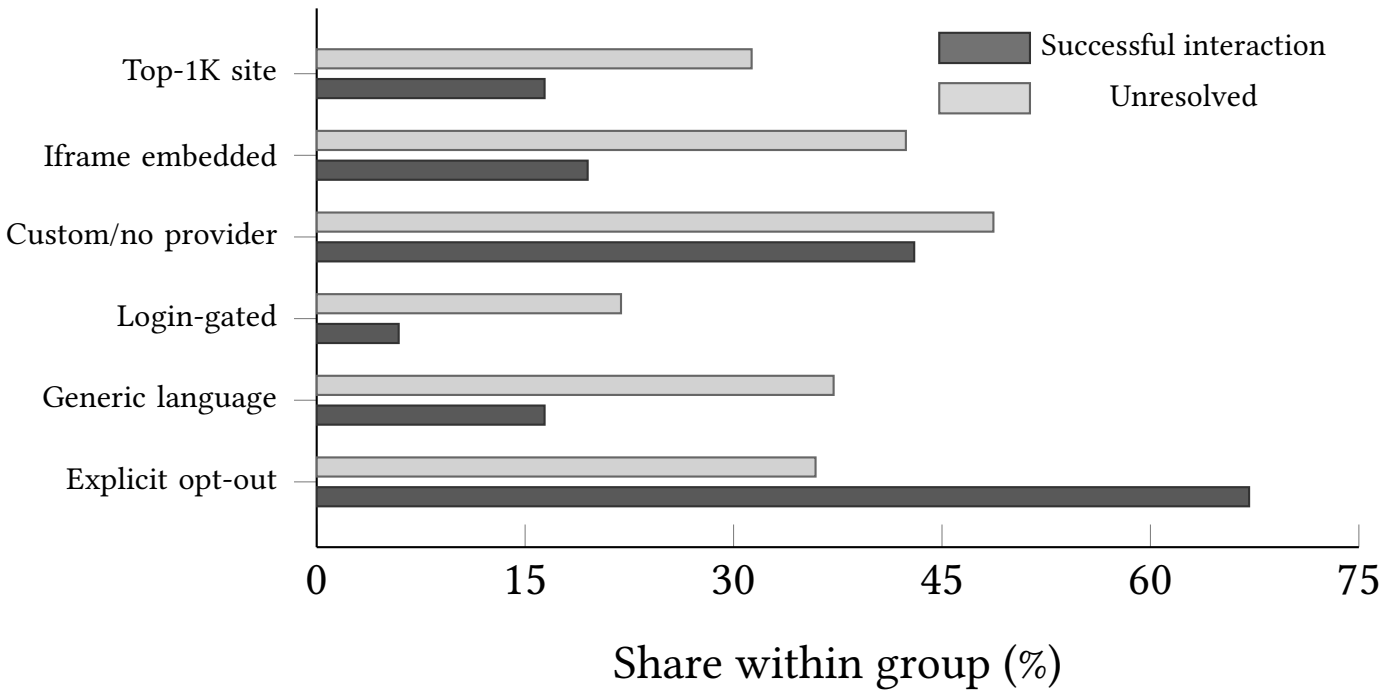
\begin{figure}[t]
\makebox[\columnwidth][c]{%
\begin{tikzpicture}
\begin{axis}[
    xbar,
    area legend,
    width=\columnwidth,
    height=5.4cm,
    xmin=0,
    xmax=75,
    xlabel={Share within group (\%)},
    symbolic y coords={
        Explicit opt-out,
        Generic language,
        Login-gated,
        Custom/no provider,
        Iframe embedded,
        Top-1K site
    },
    ytick=data,
    yticklabel style={font=\scriptsize, text width=2.35cm, align=right},
    xtick={0,15,30,45,60,75},
    bar width=3.6pt,
    y=0.54cm,
    enlarge y limits=0.16,
    legend style={
        at={(0.995,0.995)},
        anchor=north east,
        legend columns=1,
        font=\scriptsize,
        draw=none,
        fill=white,
        fill opacity=0.85,
        text opacity=1
    },
    axis x line*=bottom,
    axis y line*=left
]

\addplot[
    fill=black!65,
    draw=black!80
] coordinates {
    (67.1,Explicit opt-out)
    (16.4,Generic language)
    (5.9,Login-gated)
    (43.0,Custom/no provider)
    (19.5,Iframe embedded)
    (16.4,Top-1K site)
};

\addplot[
    fill=gray!35,
    draw=black!60
] coordinates {
    (35.9,Explicit opt-out)
    (37.2,Generic language)
    (21.9,Login-gated)
    (48.7,Custom/no provider)
    (42.4,Iframe embedded)
    (31.3,Top-1K site)
};

\legend{Successful interaction, Unresolved}
\end{axis}
\end{tikzpicture}%
}
\Description{The custom/no provider category accounts for 43.0\% of controls with successful interactions (2,088 of 4,861) and 48.7\% of unresolved controls. Unresolved controls also have higher shares of generic language, login gating, iframe embedding, and top-1K sites, and a lower share of explicit opt-out language.}
\caption{Selection profile comparing controls with successful interactions ($n=4{,}861$) and unresolved controls ($n=1{,}241$). Percentages are computed within each group. A control can belong to more than one category.}
\label{fig:unresolved_selection_profile}
\end{figure}

Figure~\ref{fig:unresolved_selection_profile} compares unresolved controls and controls with successful interactions across dimensions that affect coverage. Unresolved controls are more likely to involve login gating, generic privacy language, iframe embedding, custom or unrecognized provider signatures (48.7\% vs.\ 43.0\%), and highly ranked sites. Controls with successful interactions are more likely to expose explicit opt-out or rejection language. Categories are non-exclusive, so the figure should be read as a selection profile rather than a partition.

These comparisons show that unresolved controls are not distributed uniformly. We therefore interpret the main enforceability rates as describing controls with which the crawler successfully interacted, not all deployed privacy controls. This selection effect does not explain away the core result: among controls that could be reliably activated and evaluated, full enforcement remains uncommon and partial enforcement remains dominant.

\paragraph{Basis for claimed-boundary coding.}
Because outcome labels depend on the boundary communicated by each control, we separately examine the basis for semantic coding. Table~\ref{tab:boundary_coding_basis} shows that 3,087 successfully evaluated controls were coded from explicit privacy-reducing language, 1,421 from revealed preference categories, and 353 from narrower contextual interpretation. Thus, 92.7\% of evaluated controls received boundaries from explicit language or specific revealed settings, while 7.3\% required contextual inference. This distribution reduces, but does not eliminate, concerns that the results depend on implicit interpretation. The 1,241 unresolved controls remain outside the evaluated denominator.

\begin{table}[htbp]
\caption{Basis for claimed-boundary coding.}
\label{tab:boundary_coding_basis}
\centering
\setlength{\tabcolsep}{4pt}
\renewcommand{\arraystretch}{1.12}
\begin{tabular}{lrr}
\toprule
\rowcolor{tblheader}
\textbf{Coding basis} & \textbf{Count} & \textbf{Share} \\
\midrule
Explicit privacy-reducing language & \textbf{3,087} & \textbf{50.6\%} \\
Revealed preference categories & 1,421 & 23.3\% \\
Contextual / narrow inference & 353 & 5.8\% \\
Excluded as unresolved & 1,241 & 20.3\% \\
\midrule
\textbf{All detected controls} & \textbf{6,102} & \textbf{100.0\%} \\
\bottomrule
\end{tabular}
\end{table}

As a bounding exercise, we recomputed the headline distribution under three extreme assumptions about unresolved controls: that every unresolved control would have been enforcing, partially enforcing, or non-enforcing if measurable. This analysis is not intended as an estimate of unresolved behavior. Instead, it shows how the results for controls with successful interactions relate to the full detected-control population under the most favorable and least favorable assumptions about the unresolved controls.

\begin{table}[t]
\caption{Bounding analysis for unresolved controls. The first row reports the main analysis for controls with successful interactions ($n=4{,}861$). Remaining rows assign all unresolved controls ($n=1{,}241$) to one outcome class as an extreme assumption and compute percentages over all detected controls ($n=6{,}102$). \protect\legendchip{hlgood}{Green} marks the most favorable full-enforcement bound, \protect\legendchip{hlwarn}{Amber} marks the dominant partial-enforcement outcomes, and \protect\legendchip{hlbad}{Red} marks the upper bound on the share of non-enforcing controls.}
\label{tab:unresolved_bounds}
\centering
\small
\setlength{\tabcolsep}{4pt}
\renewcommand{\arraystretch}{1.12}
\begin{tabular}{lccc}
\toprule
\textbf{Treatment of unresolved controls} & \textbf{Enforcing} & \textbf{Partial} & \textbf{Non-enf.} \\
\midrule
Successful interactions only & 15.1\% & \hlwarn{64.6\%} & 20.3\% \\
All unresolved enforcing & \hlgood{32.4\%} & \hlwarn{51.5\%} & 16.2\% \\
All unresolved partially enforcing & 12.0\% & \hlwarn{71.8\%} & 16.2\% \\
All unresolved non-enforcing & 12.0\% & \hlwarn{51.5\%} & \hlbad{36.5\%} \\
\bottomrule
\end{tabular}
\end{table}

The bounds are sensitivity checks rather than estimates of unresolved behavior. Even under the maximally favorable assumption that all 1,241 unresolved controls would be enforcing, full enforcement would reach only 32.4\% of detected controls. Conversely, the 4,127 evaluated controls already classified as partially enforcing or non-enforcing account for 67.6\% of all 6,102 detected controls. Thus, while unresolved cases limit population-level generalization and may systematically differ from evaluated controls, they cannot eliminate the observed predominance of incomplete or absent client-visible effects under the measured classification rules.

\subsection{Most Controls Produce Partial Rather Than Complete Enforcement}

Among the 4,861 controls that could be reliably activated and evaluated, partial observable enforcement was the dominant outcome (64.6\%), compared with 15.1\% enforcing and 20.3\% non-enforcing. Table~\ref{tab:class_breakdown} shows that this pattern holds across the three control classes. Cookie opt-out and rejection controls have the highest partially enforcing share (67.1\%), revocation and reset controls have the highest non-enforcing share (29.1\%), and dashboard or personalization controls have the highest enforcing share (25.2\%). These differences illustrate variation across control types without changing the overall prevalence of incomplete observable effects.

\begin{table}[htbp]
\caption{Enforcement outcomes by control class. Unresolved controls are excluded rather than counted as non-enforcing. \protect\legendchip{hlgood}{Green} marks the highest full-enforcement rate, \protect\legendchip{hlwarn}{Amber} marks the dominant partial-enforcement outcome, and \protect\legendchip{hlbad}{Red} marks the highest non-enforcement rate.}
\label{tab:class_breakdown}
\centering
\small
\setlength{\tabcolsep}{4pt}
\renewcommand{\arraystretch}{1.12}
\begin{tabular}{@{}lrrrr@{}}
\toprule
\textbf{Control class} &
\textbf{Controls} &
\textbf{Enf.} &
\textbf{Partial} &
\textbf{Non-enf.} \\
\midrule
Cookie opt-out / rejection  & 3,204 & 12.9\% & 67.1\% & 20.0\% \\
Revocation / reset          & 718   & 11.7\% & 59.2\% & \hlbad{29.1\%} \\
Dashboard / personalization & 939   & \hlgood{25.2\%} & 60.3\% & 14.5\% \\
\midrule
\textbf{All evaluated controls} & \textbf{4,861} & \textbf{15.1\%} & \hlwarn{\textbf{64.6\%}} & \textbf{20.3\%} \\
\bottomrule
\end{tabular}
\end{table}

Because partial enforcement encompasses different degrees of observable contradiction, we further distinguish mild, moderate, and severe cases using the ordered criteria established in Section~\ref{sec:enforceability_classification}. Table~\ref{tab:partial_severity} reports the resulting mutually exclusive categories. Severity reflects the strongest remaining boundary-relevant contradiction rather than the amount of tracking activity alone or the legal severity of a privacy violation.

\begin{table}[t]
\caption{Severity of contradictions among partially enforcing controls. Percentages are computed across all controls classified as partially enforcing ($n=3{,}140$).}
\label{tab:partial_severity}
\centering
\setlength{\tabcolsep}{4pt}
\renewcommand{\arraystretch}{1.12}
\begin{tabular}{lrr}
\toprule
\textbf{Subtype} & \textbf{Count} & \textbf{Share} \\
\midrule
Mild near-miss: limited residual contradiction & 628 & 20.0\% \\
Moderate residuals: IDs or subsystems remain & 1,152 & 36.7\% \\
Severe contradiction: timing or revisit failure & 1,360 & 43.3\% \\
\midrule
\textbf{All partial} & \textbf{3,140} & \textbf{100.0\%} \\
\bottomrule
\end{tabular}
\end{table}

The severity breakdown changes how the headline result should be interpreted. Of the 3,140 partially enforcing controls, 2,512 (80.0\%) exhibit moderate or severe contradictions, while only 628 (20.0\%) are mild near-misses. Severe cases alone account for 1,360 controls, representing 43.3\% of partial cases and 28.0\% of all successfully evaluated controls. Thus, partial enforcement should not be understood primarily as near-complete enforcement: substantial contradictions involving residual state, timing, or continuity across visits remain common among the controls we evaluated.

\subsection{Activation Reduces Some Signals but Leaves Persistence and Continuity}

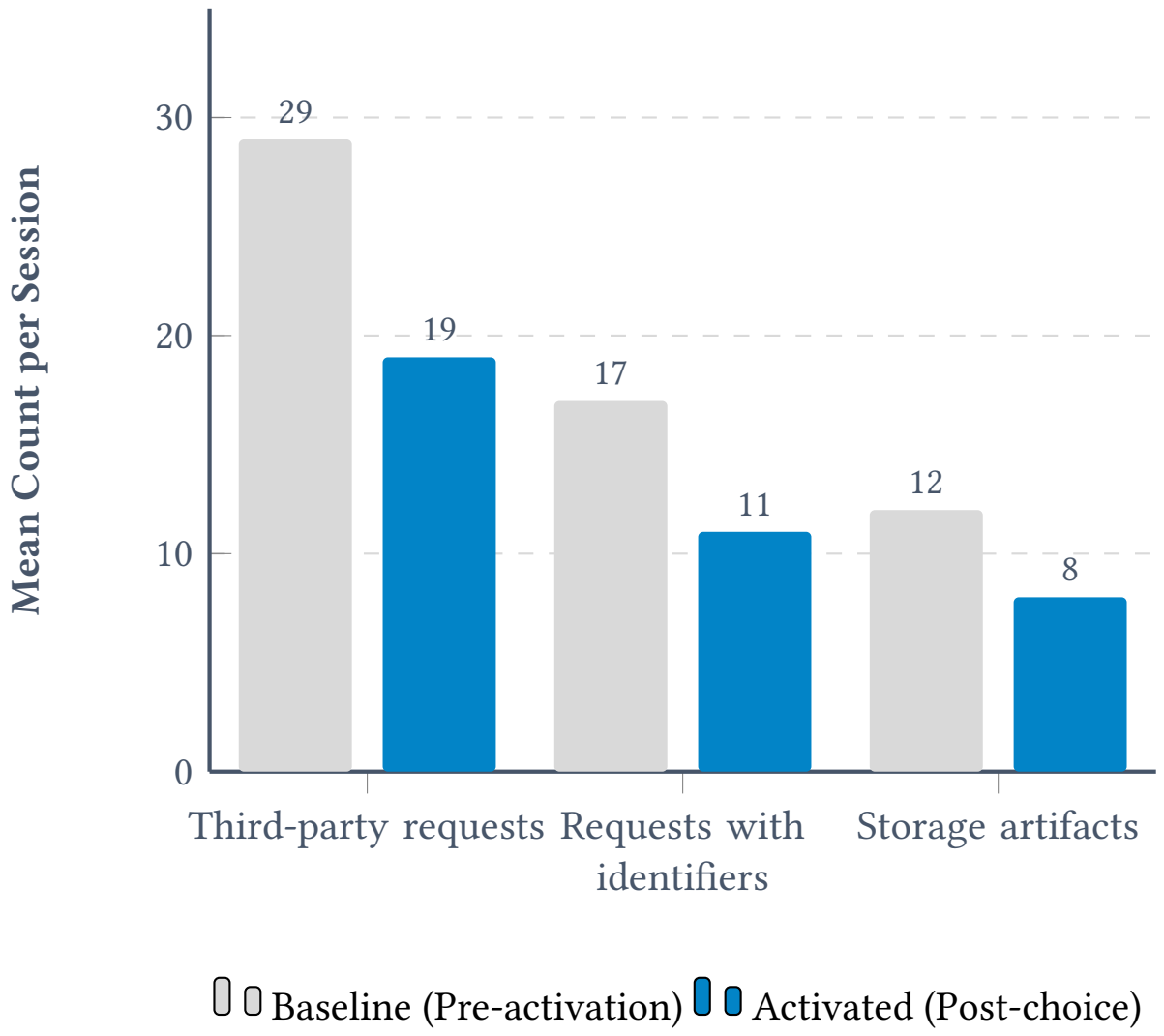
\begin{figure}[t]
    \centering
    \begin{tikzpicture}
        \begin{axis}[
            ybar=6pt, 
            bar width=22pt,
            width=0.95\columnwidth,
            height=6.8cm,
            enlarge x limits=0.25,
            ymin=0, ymax=35,
            ylabel={Mean Count per Session},
            ylabel style={font=\small\bfseries, text=slate},
            tick label style={font=\small, text=slate},
            symbolic x coords={Third-party requests, Requests with identifiers, Storage artifacts},
            xtick=data,
            x tick label style={text width=2.8cm, align=center, font=\small},
            nodes near coords,
            every node near coord/.append style={font=\footnotesize\bfseries, text=slate},
            legend style={at={(0.5,-0.25)}, anchor=north, legend columns=-1, draw=none, fill=none, font=\small},
            ymajorgrids=true,
            grid style={dashed, draw=gray!30}, 
            axis line style={draw=slate, thick}, 
            hide x axis=false,
            axis x line*=bottom,
            axis y line*=left,
        ]
        
        \addplot[fill=gray!30, draw=none, rounded corners=1pt] coordinates {
            (Third-party requests,29)
            (Requests with identifiers,17)
            (Storage artifacts,12)
        };
        
        \addplot[fill=cerulean, draw=none, rounded corners=1pt] coordinates {
            (Third-party requests,19)
            (Requests with identifiers,11)
            (Storage artifacts,8)
        };
        
        \legend{\strut Baseline (Pre-activation), \strut Activated (Post-choice)}
        \end{axis}
    \end{tikzpicture}
    \Description{A grouped bar chart showing the mean count per session before and after control activation.}
    \caption{Observable reductions in privacy-relevant signals before and after control activation. Substantial tracking-relevant behavior persists, visually reflecting the dominance of partial enforcement.}
    \label{fig:baseline_vs_activated}
\end{figure}

We next examine how privacy-relevant signals change after activation. Mean counts per session decrease from 29 to 19 for third-party requests (approximately 34.5\%), from 17 to 11 for identifier-bearing requests (35.3\%), and from 12 to 8 for storage artifacts (33.3\%). These reductions, calculated from the reported mean counts, demonstrate measurable technical effects while also showing that substantial client-visible activity remains after activation.

Revisit measurements were available for 4,032 of the 4,861 successfully evaluated controls (82.9\%). Within this revisit-eligible subset, post-activation state persists in 42.6\% of cases, continuity remains visible on revisit in 36.9\%, and continuity is clearly severed in 24.8\%. These outcomes are non-exclusive because state persistence and revisit continuity capture related but distinct properties of observable behavior. Revisit findings therefore describe the eligible subset rather than all evaluated controls, and the 30-minute observation window does not establish longer-term durability.

Timing provides a further dimension of these observed effects. Privacy-relevant requests or storage writes sometimes occur before meaningful choice, while some post-activation reductions emerge only after identifiers have been established. Together with the persistent state and revisit continuity reported above, these findings reveal a central distinction relevant to \textbf{RQ2}: activating a privacy control frequently changes client-visible behavior, but the resulting changes do not necessarily cover all boundary-relevant mechanisms or persist across subsequent visits. The measurable reductions therefore demonstrate that many controls have technical effects, while their residual activity and continuity show why request reduction alone is insufficient to establish observable enforcement.

\subsection{Recurring Observable Failure Signatures Across Control Types}

\begin{figure}[htb]
    \centering
    \begin{tikzpicture}
        \begin{axis}[
            xbar,
            y dir=reverse,
            bar width=10pt,
            width=0.78\columnwidth,
            height=5.5cm,
            xmin=0, xmax=65,
            xtick={0,20,40,60},
            xlabel={Share of controls (\%)\\$n=4{,}032$ for residual state persistence and $n=4{,}861$ otherwise},
            xlabel style={align=center, xshift=-36pt},
            label style={font=\footnotesize},
            symbolic y coords={
                Partial subsystem coverage,
                Pre-choice activity,
                Residual state persistence,
                Delayed enforcement,
                Strict mismatch,
                Weak / implicit mismatch
            },
            ytick=data,
            y tick label style={align=right, font=\footnotesize}, 
            nodes near coords={\pgfmathprintnumber\pgfplotspointmeta\%},
            nodes near coords align={horizontal},
            every node near coord/.append style={font=\footnotesize},
            xmajorgrids=true,
            grid style=dashed,
        ]
        \addplot[fill=tblblue, draw=none, text=textdark] coordinates {
            (52.9,Partial subsystem coverage)
            (45.8,Pre-choice activity)
            (42.6,Residual state persistence)
            (41.8,Delayed enforcement)
            (34.2,Strict mismatch)
            (24.5,Weak / implicit mismatch)
        };
        \end{axis}
    \end{tikzpicture}
    \Description{A horizontal bar chart showing six non-exclusive observable signatures: partial subsystem coverage (52.9\%), pre-choice activity (45.8\%), residual state persistence (42.6\% of the 4,032 controls with revisit measurements), delayed enforcement (41.8\%), strict interface--effect mismatch (34.2\%), and weak or implicit mismatch (24.5\%). The other five percentages use all 4,861 successfully evaluated controls. Pre-choice activity is not necessarily an enforcement contradiction.}
    \caption{Prevalence of non-exclusive observable signatures. Residual state persistence (42.6\%) is based on the 4,032 controls with revisit measurements. The other five percentages use all 4,861 successfully evaluated controls. Pre-choice activity is reported separately and contributes to an enforcement contradiction only when the represented boundary includes a pre-choice expectation. Other signatures capture residual or delayed effects following activation.}
    \label{fig:failure_modes_bar}
\end{figure}
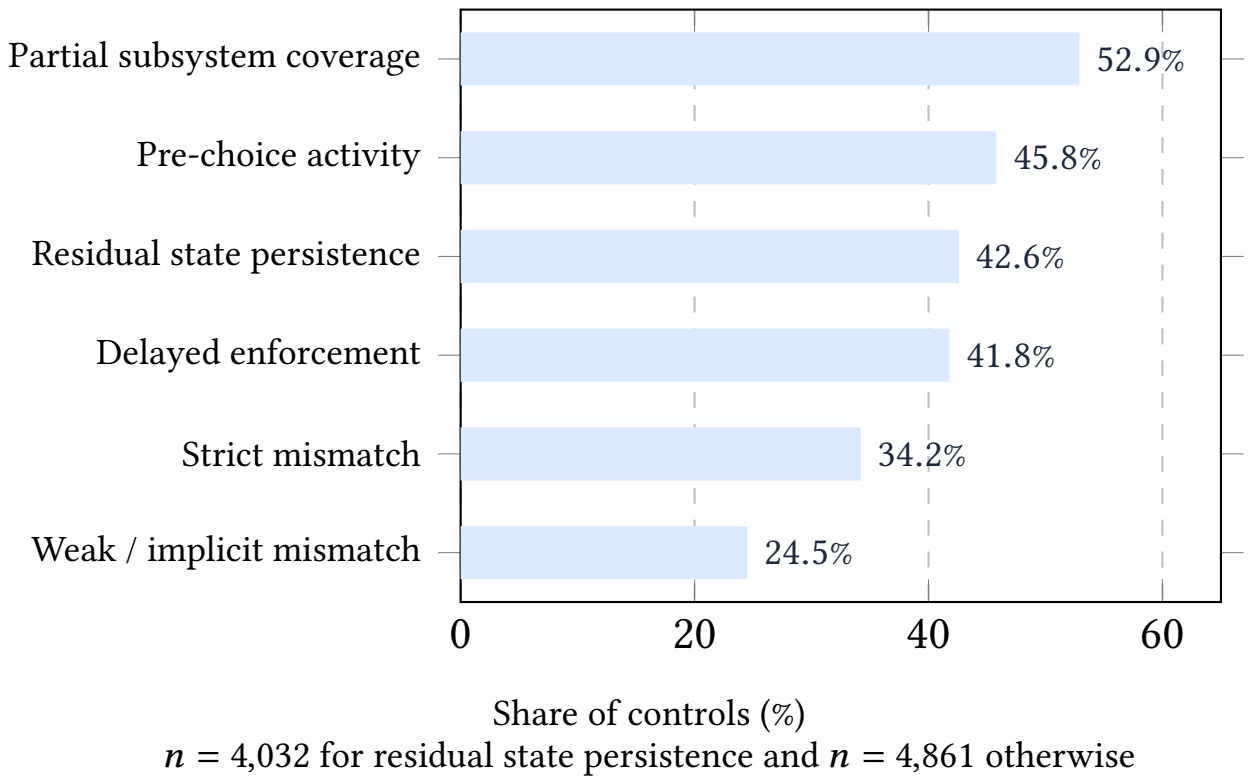

Although implementation details differ across pages, the same failure patterns recur across much of the measured population. Figure~\ref{fig:failure_modes_bar} summarizes these patterns and their prevalence at scale. Because a single control can exhibit multiple failure modes, the categories are overlapping rather than mutually exclusive. Across all 4,861 successfully evaluated controls, the most common signatures were partial subsystem coverage (52.9\%), pre-choice activity (45.8\%), and delayed enforcement (41.8\%). We assessed residual state persistence separately and observed it in 42.6\% of the 4,032 controls with revisit measurements. We also report interface--effect mismatch in two forms: strict mismatch, where the interface uses explicit privacy-reducing language, and weak or implicit mismatch, where the surrounding interaction context suggests a privacy boundary but the wording is less direct.

The recurring signatures provide the empirical characterization sought in \textbf{RQ3}, demonstrating that incomplete observable enforcement can manifest through several distinguishable patterns rather than a single failure mechanism. Some controls alter selected subsystems while leaving other boundary-relevant activity intact; others exhibit residual identifiers, delayed effects, or continuity on revisit. These patterns are identified through control-specific evidence rules and may overlap within the same control, but they do not uniquely reveal their underlying implementation causes. Importantly, pre-choice activity constitutes a material contradiction only when the coded boundary includes a corresponding pre-choice expectation, rather than automatically indicating that a subsequently activated opt-out was not honored.

\subsection{Enforcement Outcomes by Detected Consent Infrastructure}

\begin{table*}[t]
\caption{Enforcement outcomes by detected consent infrastructure among controls with successful interactions. \protect\legendchip{hlwarn}{Amber} marks the modal partial-enforcement outcome, \protect\legendchip{hlbad}{Red} marks the highest non-enforcing share, and \protect\legendchip{hlneutral}{Gray} marks the aggregate row.}
\label{tab:vendor_breakdown}
\centering
\small
\renewcommand{\arraystretch}{1.12}
\begin{tabular}{lrrrr}
\toprule
\textbf{Provider / type} &
\textbf{$n$} &
\textbf{Enforcing} &
\textbf{Partially enforcing} &
\textbf{Non-enforcing} \\
\midrule
OneTrust & 1,314 & 190 (14.5\%) & \hlwarn{874 (66.5\%)} & 250 (19.0\%) \\
Quantcast Choice & 612 & 96 (15.7\%) & \hlwarn{405 (66.2\%)} & 111 (18.1\%) \\
Didomi & 396 & 72 (18.2\%) & \hlwarn{258 (65.2\%)} & 66 (16.7\%) \\
Cookiebot & 451 & 80 (17.7\%) & \hlwarn{310 (68.7\%)} & 61 (13.5\%) \\
Custom implementations & 2,088 & 296 (14.2\%) & \hlwarn{1,293 (61.9\%)} & \hlbad{499 (23.9\%)} \\
\midrule
\rowcolor{hlneutral}
\textbf{All attributed controls} & \textbf{4,861} & \textbf{734 (15.1\%)} & \hlwarn{3,140 (64.6\%)} & \textbf{987 (20.3\%)} \\
\bottomrule
\end{tabular}
\end{table*}

We group controls by the consent infrastructure visible in the client-side deployment, including CMP signatures and custom implementations. These labels identify observed site-level deployments, not responsibility for the resulting behavior. A CMP-managed interface may record or propagate consent state, while the site owner, tag manager configuration, embedded scripts, and downstream third parties may determine whether requests, identifiers, or continuity mechanisms actually change after activation.

Partial enforcement is the modal outcome in every detected infrastructure group, ranging from 61.9\% for custom implementations to 68.7\% for Cookiebot-managed deployments. Custom implementations show a 23.9\% non-enforcing share, compared with 13.5\% for Cookiebot-managed deployments, a descriptive difference of 10.4 percentage points. These differences characterize observed site-level deployments; they do not establish that a particular consent-management provider caused the remaining behavior, which may depend on the configuration of the site, the behavior of tag managers, or the actions of embedded third parties.

\subsection{Representative Failure Anatomies}

\begin{figure*}[ht]
    \centering
    \includegraphics[width=\textwidth]{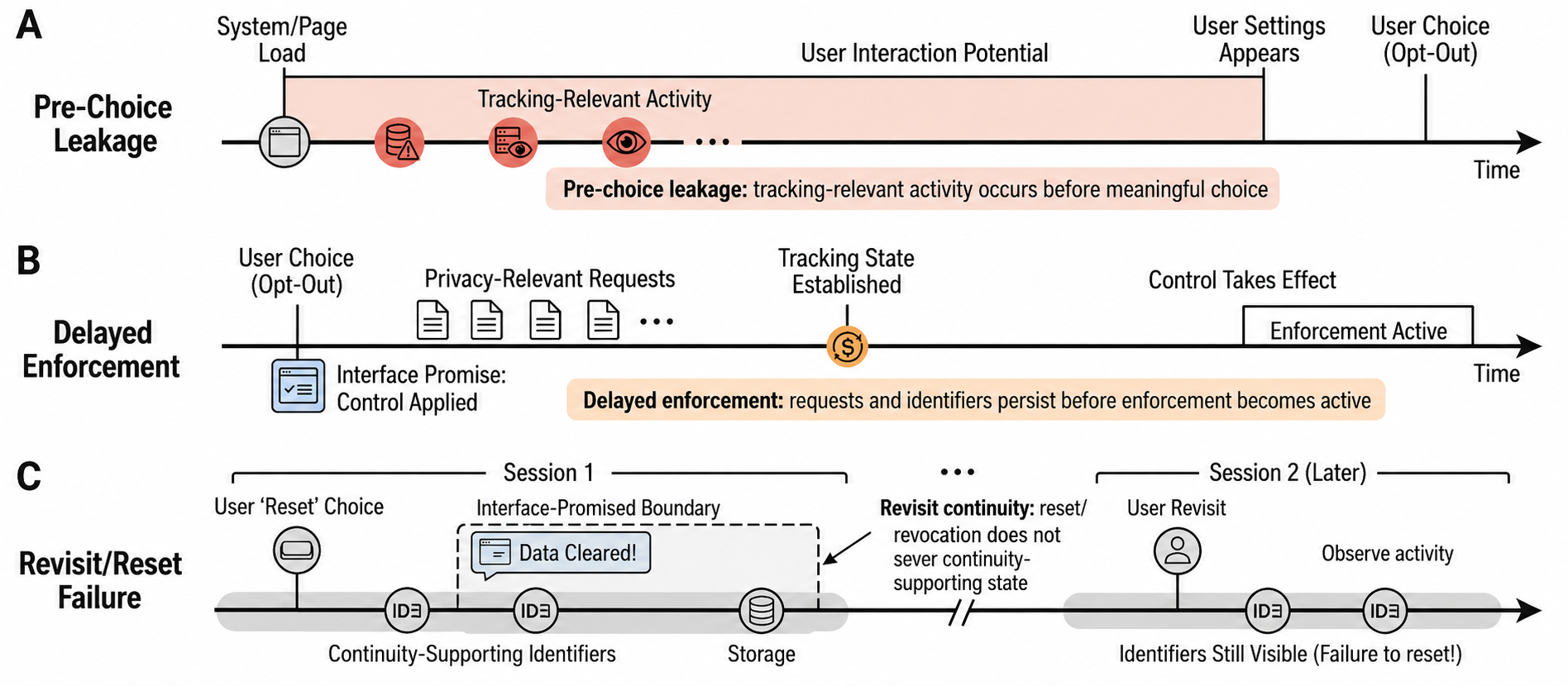}
    \caption{Representative timelines of observable privacy-control behavior. (A) Privacy-relevant activity before meaningful choice, which constitutes a contradiction only when the represented boundary includes a pre-choice expectation. (B) Delayed technical effects following interface confirmation. (C) Continuity-supporting identifiers reappearing after reset or revocation.}
    \Description{Three trace-level timelines illustrate recurring observable privacy-control discrepancies. Panel A shows tracking-relevant activity before a cookie rejection control becomes actionable, followed by reduced activity after activation. Panel B shows continued activity after preference confirmation and a later reduction. Panel C shows a reset or revocation action followed by the reappearance of a continuity-supporting identifier on revisit.}
    \label{fig:failure_timeline}
\end{figure*}

Aggregate results show how often privacy controls under-enforce; trace-level examples show how the breakdown unfolds. Figure~\ref{fig:failure_timeline} presents three anonymized cases illustrating pre-choice activity, delayed enforcement, and revisit continuity after apparent reset or revocation. These examples report only client-visible evidence and should be read as observable failure anatomies rather than complete causal reconstructions of backend behavior.

\paragraph{Case 1: Pre-choice activity before meaningful activation.}
A cookie-banner ``Reject all'' control reduced third-party activity after activation, but tracking-relevant requests and identifiers had already appeared before the control became meaningfully actionable. This trace demonstrates pre-choice collection alongside a later observable reduction. Pre-choice activity alone does not establish failure to honor the subsequent rejection; it contributes to a material contradiction only when the coded boundary includes a first-visit or pre-choice expectation. The case illustrates why timing evidence must be interpreted together with the interface's specific claim.

\paragraph{Case 2: Delayed enforcement after interface confirmation.}
In the delayed-enforcement case, a CMP-managed preference flow displayed confirmation shortly after the user disabled advertising and analytics categories, but tracking-relevant requests continued during the immediate post-click window and previously established identifiers remained stable. A later reload showed reduced request activity, suggesting eventual propagation rather than immediate enforcement. We classify the case as partially enforcing because the interface represented the choice as complete before the relevant technical effect was fully visible.

\paragraph{Case 3: Reset or revocation with continuity visible on revisit.}
In this reset/revocation case, the interface indicated that privacy-related state had been cleared, and some client-visible storage entries were removed. However, the continuity-supporting identifier relevant to the represented reset boundary remained stable and reappeared in request-side state on revisit. The observed storage changes did not demonstrate a reduction in the continuity mechanism governed by this boundary. We therefore classify the case as non-enforcing with respect to that continuity-specific expectation, rather than crediting unrelated or insufficient changes in state as evidence of improvement for this class of controls.

Together, these cases show why aggregate request reduction alone is insufficient for evaluating privacy-control enforceability. The relevant question is not only whether behavior changes but also whether the change takes effect early enough, covers enough of the relevant activity, and lasts long enough to support the privacy boundary communicated by the interface.
\section{Discussion}

The results should be read as evidence about observable enforceability, not as proof of backend policy failure, legal non-compliance, or undisclosed downstream data use. A persistent request, stable identifier, or revisit artifact can show that client-visible continuity remains, but it does not by itself establish how the data are used server-side or how a regulator would classify the practice.

\subsection{From Interface Choice to System Accountability}

Privacy controls are often implemented as interface components layered over complex data-processing systems. In such architectures, the component that records or displays a privacy choice may be only loosely coupled to the scripts, tags, storage mechanisms, and third-party services that govern disclosure and continuity. We observed cases in which the interface confirmed a choice while downstream behavior changed only in part, after a delay, or in selected subsystems. Loose coupling could explain these patterns, although the traces cannot identify which component caused the discrepancy between the confirmation and the observed behavior.

The provider and failure-mode patterns suggest that observable enforceability may also depend on ecosystem integration. A first-party service may expose a privacy control while relying on analytics, advertising, consent-management, or infrastructure components that continue operating after activation. Auditing privacy controls therefore requires evaluating the observable transition from interface event to client-visible system behavior, not only whether a control is present or a preference has been recorded. This aligns with broader audit-oriented work that frames measurement as a means of holding sociotechnical systems accountable when their behavior would otherwise remain opaque~\cite{sandvig2014auditing,raji2020closing}.

\subsection{Design and Evaluation Implications}

A confirmation that a service has saved a preference should make clear whether the service has also applied it. Privacy indicators' timing and placement shape user interpretation~\cite{egelman2009timing}. Interfaces should communicate the scope, timing, and durability of a change, rather than confirming success when effects remain partial or delayed. Table~\ref{tab:design_implications} translates these findings into design requirements for making privacy choices and their observable effects inspectable.

\begin{table*}[htbp]
\caption{Design requirements for enforceable privacy controls.}
\label{tab:design_implications}
\centering
\small
\renewcommand{\arraystretch}{1.16}
\begin{tabularx}{\textwidth}{
  >{\raggedright\arraybackslash}p{3.0cm}
  >{\raggedright\arraybackslash}X
  >{\raggedright\arraybackslash}X
}
\toprule
\textbf{Requirement} &
\textbf{Interface implication} &
\textbf{System implication} \\
\midrule

State the boundary without overpromising &
Controls should clearly communicate what the choice changes and what remains outside its scope. Broad labels such as ``reject all,'' ``turn off tracking,'' or ``reset'' should not imply wider effects than the implementation supports. &
Preference state should be mapped to the specific downstream scripts, categories, identifiers, and storage locations governed by the control. \\

Make timing visible &
Interfaces should distinguish between saving a choice, applying a choice, and completing enforcement. If propagation requires a page reload or takes time, the interface should not immediately present the choice as fully applied. &
Non-essential requests and identifier writes should be blocked until the user has a meaningful opportunity to choose, and propagation status should be observable. \\

Design reset and revocation as continuity changes &
Reset, revoke, and clear controls should explain what happened to existing identifiers, preference state, or personalization history, including what was cleared, rotated, or retained and what may reappear on revisit. &
Continuity-supporting state should be cleared or rotated across cookies, browser storage, request parameters, and downstream subsystems when governed by the control. \\

Provide privacy receipts &
After activation, the interface should provide a short record of what changed: disabled categories, timing of effect, persistence of the choice, and any residual processing. &
Receipts should be backed by auditable state rather than confirmation text alone, and could expose machine-readable evidence for browsers, auditors, or regulators. \\

Support inspectable implementation &
Interfaces should avoid treating privacy choice as a purely visual state. Users, auditors, and tools should be able to verify whether the represented boundary has taken effect. &
CMPs and privacy frameworks should expose standardized signals for consent propagation, enforcement completion, identifier handling, and subsystem coverage. \\

\bottomrule
\end{tabularx}
\end{table*}

\paragraph{Making enforcement state visible.} Interfaces should distinguish a preference the service has \emph{saved} from a change that is still \emph{propagating}. A \emph{verified} status should identify who checked which effect. For example, a browser could confirm that a specific identifier was removed from local storage. Reset and personalization controls should clarify whether existing identifiers were cleared or only future use was disabled. These statuses communicate incomplete enforcement without exposing raw network traces.

\paragraph{Audience-specific enforcement feedback.} For ordinary users, feedback should explain what changed, what remains pending, and what they can do next. A setting might distinguish ``Your choice was saved'' from ``Advertising preferences are still being applied.'' If enforcement remains incomplete, users could review affected categories, retry the action, or return to the setting later without having to interpret the underlying network traces.

Prior work on graphical interfaces for Global Privacy Control and browser-mediated data transparency provides relevant precedents for making privacy choices and data practices more inspectable~\cite{zimmeck2024gpcgui,zimmeck2024transparency}. Building on these directions, richer machine-readable privacy receipts could expose affected purposes, timestamps, propagation states, and subsystem coverage for browsers, auditors, and regulators. Importantly, implementation-reported completion must not be conflated with independent verification of the system's technical behavior or of compliance on the backend.

\paragraph{Implications for HCI evaluation.}
These proposals address the design implications raised by \textbf{RQ4} while opening concrete opportunities for HCI research. Future studies could evaluate whether users understand the distinctions among a saved preference, a pending change, and an independently verified effect, whether enforcement-status feedback supports informed action without increasing confusion or privacy fatigue, and how interfaces communicate uncertainty without overstating technical guarantees. Combining comprehension and usability evaluations with independent technical audits would help determine whether these designs make privacy-control outcomes more understandable and actionable.

\subsection{Evaluating Privacy Choices and Their Effects}

A usability study can examine whether people find a control, understand its scope, and select the option they intend~\cite{acquisti2017nudges,im2023lessismore,masood2025usability}. An enforceability audit can then trace whether and when the system's observable behavior changes in line with that choice. Dark patterns can steer people toward a different option or make their preferred option harder to reach~\cite{gray2018darkpatterns,nouwens2020darkpatterns}. Even when a person selects the intended option, the system may apply it late or only in part. Both problems can occur in the same interaction.

Figure~\ref{fig:failure_timeline}(B) illustrates why the timing of feedback matters. The interface displayed a confirmation shortly after the advertising and analytics categories were disabled. Tracking-relevant requests continued immediately after the click, and we observed fewer requests after a later reload. Our audit documents this sequence without inferring how users interpreted the confirmation or attributing deceptive intent. To test what a confirmation communicates, researchers could ask participants whether they expect the change to apply to the current page or only to subsequent page loads. They could then compare those expectations with the timing of changes in browser traces from the same interaction.

\subsection{Limitations and Future Directions}

Our findings are subject to several limitations concerning measurement visibility, semantic interpretation, and population coverage. First, the audit observes client-visible requests, identifiers, state, and revisit behavior rather than backend processing or legal compliance. Continued activity may support a boundary-relevant contradiction, but the absence of observable signals does not establish that undisclosed processing has ceased. Some requests and persistent artifacts also serve operational, security, or consent-recording purposes. We therefore interpret ambiguous signals conservatively and place greater evidentiary weight on cases in which requests, identifiers, and observations on a return visit all point to the same conclusion.

Second, the measured population is limited by control accessibility and the standardized interaction policy. Login-gated settings, inaccessible iframes, unstable interfaces, and ambiguous controls may remain unresolved, making the successfully evaluated subset non-representative of all deployed privacy controls. Moreover, real users may interact at different times, navigate different settings, select different preference combinations, or arrive with prior state. Our results consequently characterize reproducible privacy-reducing interaction paths under the measured configuration rather than every possible user experience.

Lastly, geographic context and observation duration constrain generalization. Recent cross-country studies have documented regional differences in cookie-banner deployment, consent-management infrastructure, and observed cookie-consent violations~\cite{nouwens2025crosscountry,tang2025cookieglobal}. Privacy interfaces may therefore communicate different boundaries across jurisdictions, while our standardized locale and two US network vantage points do not capture all regional variants. The 30-minute revisit supports short-term continuity analysis but cannot establish long-term durability. Future work should combine cross-region and authenticated audits with longer-term revisits, server-side instrumentation, and human-centered evaluations of how people understand and act on enforcement-status feedback. These extensions would help separate interface comprehension, propagation delays, and backend behavior that the present audit cannot fully resolve.
\section{Conclusion}

Privacy controls are often treated as the interface through which users exercise meaningful choice over tracking, personalization, retention, and data sharing. This paper argues that such controls should be evaluated not only by whether they are present, visible, or usable, but also by whether activation produces observable technical effects consistent with the privacy boundary communicated by the interface. We call this property \emph{privacy-control enforceability}.

Through a large-scale before/after/revisit audit of web privacy controls, we find that full enforcement is the minority outcome in our measured setting. Many controls produce partial effects: they may reduce selected requests or alter the visible interface state while residual identifiers, storage, delayed effects, or revisit continuity remain observable. These findings show that the central problem is not only the absence of privacy controls but also the gap between the privacy choice an interface offers and how the system behaves after the user makes that choice.

We contribute privacy-control enforceability as a measurement concept for connecting usable privacy, compliance auditing, and web measurement. By treating privacy controls as accountable interaction points, this work highlights the need for privacy interfaces whose effects are not only understandable to users but also observable, timely, and technically verifiable.

\section{Declaration of the Use of AI}
We used ChatGPT (GPT-5.6 sol) to check grammar, refine wording, annotate data as an LLM judge, and generate figures. The tool did not change the original meaning of the text, nor did it introduce any new references or knowledge.

\bibliographystyle{ACM-Reference-Format}
\bibliography{refs}

\appendix

\section{Semantic Coding Guide for Claimed Privacy Boundaries}
\label{app:semantic_coding}

We coded the claimed privacy boundary conservatively from visible interface language and revealed control categories. The coding goal was not to infer legal compliance or backend policy, but to assign the narrowest privacy-reducing boundary that the interface communicated and that we could evaluate using the signals observable from the client during the audit.

The coding proceeded in two stages. Annotators first identified explicit privacy-reducing actions in visible text, such as rejecting optional cookies, disabling tracking, withdrawing consent, or resetting preferences. For generic labels, they inspected revealed categories, including analytics, advertising, personalization, sale/sharing, or continuity state, to establish a narrower testable boundary. If neither the text nor the revealed categories supported a stable interpretation, we marked the control as unresolved and did not assign it to any of the three enforcement categories.

\begin{table*}[t]
\caption{Semantic coding guide for mapping interface language to claimed privacy boundaries.}
\label{tab:appendix_semantic_coding}
\centering
\small
\setlength{\extrarowheight}{4pt}
\renewcommand{\arraystretch}{1.2}
\begin{tabularx}{\textwidth}{
  >{\raggedright\arraybackslash\hsize=0.8\hsize}X
  >{\raggedright\arraybackslash\hsize=0.8\hsize}X
  >{\raggedright\arraybackslash\hsize=1.2\hsize}X
  >{\raggedright\arraybackslash\hsize=1.2\hsize}X
}
\toprule
\appendixtableheader
\thd{Interface cue} &
\thd{Coding decision} &
\thd{Claimed boundary} &
\thd{Expected observable effect} \\
\midrule

\uicue{Reject all}, \uicue{Decline optional cookies}, \uicue{Opt out of tracking} & {Cookie opt-out / rejection} &
Reduced non-essential tracking, analytics, advertising, or cross-site measurement activity. &
Tracking-relevant third-party requests should decrease; continuity-supporting identifiers should not persist or reappear after rejection. \\

\appendixrow
\uicue{Manage preferences}, \uicue{Customize settings}, followed by advertising / analytics / personalization toggles &
Revealed-category boundary &
The boundary is limited to the categories exposed in the preference panel. &
Requests, storage, or identifiers associated with disabled categories should decrease; unrelated operational activity is not treated as failure by itself. \\

\uicue{Do not sell or share my personal information} &
Sale/sharing or advertising-related opt-out &
Reduced sale/sharing- or advertising-related observable signals. &
Advertising, audience-measurement, or sharing-related requests and identifiers should decrease where client-visible. \\

\appendixrow
\uicue{Turn off personalization}, \uicue{Disable personalized ads} &
Dashboard / personalization control &
Reduced personalization- or advertising-supporting behavior. &
Personalization or advertising identifiers, requests, or storage artifacts should be removed, reduced, or rotated where client-visible. \\

\uicue{Reset}, \uicue{Clear preferences}, \uicue{Withdraw consent}, \uicue{Revoke consent} &
Revocation / reset &
Previously established consent, preference, or continuity state should be weakened, cleared, rotated, or made unusable. &
Continuity-supporting cookies, storage entries, or request-side identifiers should be removed, rotated, or absent on revisit. \\

\appendixrow
\uicue{Privacy settings}, \uicue{Learn more}, \uicue{Customize}, without a revealed disabling action &
Unresolved / excluded &
No stable privacy-reducing boundary assigned. &
Excluded from boundary-sensitive enforcement analysis. \\

\bottomrule
\end{tabularx}
\end{table*}

\begin{table*}[t]
\caption{Rules for borderline semantic cases.}
\label{tab:appendix_borderline_cases}
\centering
\setlength{\tabcolsep}{4pt}
\renewcommand{\arraystretch}{1.14}
\begin{tabular}{p{3.5cm}p{5.2cm}p{5.6cm}}
\toprule
\appendixtableheader
\textbf{Borderline case} &
\textbf{Rule used} &
\textbf{Reason} \\
\midrule

\textbf{Generic management label} &
Do not code as privacy-reducing unless the revealed panel exposes specific opt-out, disabling, reset, or revocation actions. &
Avoids treating navigation labels as substantive privacy promises. \\

\addlinespace
\appendixrow
\textbf{Broad first-layer language but narrow revealed categories} &
Use the narrower revealed boundary. &
Reduces the risk of over-attributing a broad boundary to the interface. \\

\addlinespace
\textbf{Do-not-sell/share language} &
Code as sale/sharing- or advertising-related, not as a promise to stop all third-party activity. &
Accounts for the narrower legal and technical meaning of sale/sharing controls. \\

\addlinespace
\appendixrow
\textbf{Reset or revocation language} &
Evaluate primarily through continuity state, not total request disappearance. &
Reset/revocation usually concerns prior state, consent, or linkage rather than all network activity. \\

\addlinespace
\textbf{Backend-only or account-policy controls} &
Exclude unless the interface communicates a client-visible boundary. &
A client-side audit cannot verify purely backend processing changes. \\

\addlinespace
\appendixrow
\textbf{Conflicting or unstable interface states} &
Mark unresolved instead of assigning an enforcement label. &
Avoids conflating crawler uncertainty with site-level non-enforcement. \\

\bottomrule
\end{tabular}
\end{table*}

\begin{table*}[t]
\caption{Reconstructed examples showing how interface cues are mapped to coded boundaries, expected observable effects, observed trace patterns, and final labels.}
\label{tab:appendix_semantic_examples}
\centering
\small
\setlength{\extrarowheight}{4pt}
\renewcommand{\arraystretch}{1.2}
\begin{tabularx}{\textwidth}{
  >{\raggedright\arraybackslash\hsize=0.8\hsize}X
  >{\raggedright\arraybackslash\hsize=0.8\hsize}X
  >{\raggedright\arraybackslash\hsize=1.1\hsize}X
  >{\raggedright\arraybackslash\hsize=1.3\hsize}X
  >{\raggedright\arraybackslash\hsize=1.0\hsize}X
}
\toprule
\appendixtableheader
\thd{Interface cue} &
\thd{Coded boundary} &
\thd{Expected observable effect} &
\thd{Observed trace pattern} &
\thd{Final label} \\
\midrule

``Reject all'' on a cookie banner &
Cookie opt-out / rejection &
Tracking-relevant optional requests decrease; continuity-supporting identifiers do not persist or reappear after rejection. &
Advertising and analytics requests decrease, but a stable identifier remains in storage and reappears on revisit. &
\hlwarn{\sffamily\textcolor{markwarn}{\faExclamationTriangle} Partially enforcing} \\

\appendixrow
``Manage preferences'' followed by analytics and advertising toggles &
Revealed-category boundary for disabled categories &
Requests, storage, or identifiers associated with disabled analytics or advertising categories decrease. &
Disabled-category requests decrease, and no stable category-relevant identifier remains visible on revisit. &
\hlgood{\sffamily\textcolor{markgreen}{\faCheckCircle} Enforcing} \\

``Do not sell or share my personal information'' &
Sale/sharing- or advertising-related opt-out &
Advertising, audience-measurement, or sharing-related observable signals decrease where client-visible. &
The interface confirms the opt-out, but advertising or audience-measurement requests continue with stable identifiers. &
\hlbad{\sffamily\textcolor{markred}{\faTimesCircle} Non-enforcing} \\

\appendixrow
``Turn off personalized ads'' &
Dashboard / personalization control &
Personalization- or advertising-supporting identifiers, requests, or storage artifacts are removed, reduced, or rotated. &
Advertising-related request activity decreases after activation, but the same continuity-supporting advertising identifier remains stable on revisit. &
\hlwarn{\sffamily\textcolor{markwarn}{\faExclamationTriangle} Partially enforcing} \\

``Reset preferences'' or ``Withdraw consent'' &
Revocation / reset &
Previously established consent, preference, or continuity state is cleared, rotated, weakened, or absent on revisit. &
Preference state changes after reset, but the same continuity-supporting cookie reappears on revisit. &
\hlwarn{\sffamily\textcolor{markwarn}{\faExclamationTriangle} Partially enforcing} \\

\bottomrule
\end{tabularx}
\end{table*}

Semantic coding established the expected boundary, not the enforcement label. Labels were assigned by comparing baseline, activated, and revisit traces with that boundary's observable expectations (Table~\ref{tab:appendix_semantic_examples}). Similar interface language could therefore receive different labels when the evidence differed across requests, identifiers, timing, or observations on a return visit.

\section{Request and Identifier Classification}
\label{app:classification_details}

To assess tracking relevance, we combined endpoint categories, identifier-bearing requests, and activity corroborated by persistence or revisit continuity. The taxonomy covered advertising, analytics, audience measurement, consent management, and personalization. We evaluated request destinations and endpoint patterns in context, rather than assuming all traffic to listed providers was tracking-relevant. Mixed-purpose endpoints were assessed using request path, initiator, purpose, and supporting identifier or revisit evidence.

\paragraph{Taxonomy construction and provenance.}
The taxonomy combined crawl-window snapshots of EasyPrivacy, Disconnect Tracking Protection, and DuckDuckGo Tracker Radar with manually reviewed consent-management platform signatures. We normalized and deduplicated registrable domains and added endpoint patterns where needed. It matched 2,480 distinct eTLD+1 destinations across five purpose families: advertising, analytics, audience measurement, consent management, and personalization. For ambiguous or mixed-purpose endpoints, membership alone was insufficient; assigning a contradiction required supporting evidence from the request context, observed identifiers, or a return visit.

Identifier classification considered relevant keys, value stability, and reappearance across measurement conditions. Transient tokens,
cache busters, page-local counters, and anti-cross-site request forgery (CSRF) tokens were excluded where identifiable.

\paragraph{Evidence attribution.}
Among 3,140 partially enforcing controls, three disjoint evidence groups emerged: 380 (12.1\%) had taxonomy-only contradiction evidence without independent identifier or revisit corroboration; 1,900 (60.5\%) combined taxonomy with identifier or revisit evidence; and 860 (27.4\%) had other boundary-relevant evidence without taxonomy matches. Thus, 2,760 (87.9\%) were not taxonomy-only. In the evidence ablation (Table~\ref{tab:evidence_ablation}), request-only classification increased the enforcing share from 15.1\% to 31.6\%. Neither provider membership nor request reduction alone explains the full classification.

As an additional conservative bounding exercise, we consider the extreme assumption that all 380 taxonomy-only partially enforcing cases would instead be labeled enforcing if their taxonomy-based contradiction evidence were disregarded. With all other classifications held fixed, the enforcing share would increase from 15.1\% to 22.9\%, while partial enforcement would remain the largest category at 56.8\% (2,760 of 4,861 controls). This hypothetical reclassification is not a rerun of the classifier, but shows that partial enforcement remains the dominant outcome even when all taxonomy-only contradictions are reassigned in the most favorable direction.

\paragraph{Common classification ambiguities.}
Potential false positives included consent logging, content delivery infrastructure, security requests, and operational telemetry. Potential false negatives included unrecognized tracker domains and tracking activity not visible to the client. We report only categories supported by the manual error review.

\paragraph{Reference-label evaluation.}
We evaluated request and identifier classifications against reference labels reviewed by human annotators. The request-classification assessment comprised 600 records, with 200 true positives, 20 false positives, 27 false negatives, and 353 true negatives, yielding a precision of 0.91 and a recall of 0.88. The identifier-classification assessment comprised 500 candidate artifacts, with 177 true positives, 22 false positives, 29 false negatives, and 272 true negatives, yielding a precision of 0.89 and a recall of 0.86. Annotation considered provider identity, request context, identifier stability, and relevance to the represented privacy boundary. Disagreements were resolved by reviewing the client-visible evidence relevant to the request or identifier in question.

\section{Additional Validation Details}
\label{app:validation_details}

\paragraph{Validation sampling protocol.}
From 9,214 reachable pages, we selected a 720-page validation set stratified by initial audit outcome rather than population prevalence: 480 controls with which the crawler successfully interacted, 120 unresolved cases, and 120 detector-negative pages. The 480 successful cases comprised 316 cookie rejection controls, 71 revocation/reset controls, and 93 dashboard/personalization controls; the breakdown by infrastructure was 130 OneTrust, 60 Quantcast, 39 Didomi, 45 Cookiebot, and 206 custom or other implementations. These are two dimensions of the same 480 cases. Unresolved and detector-negative cases supported assessment of interaction limitations and missed controls.

The semantic-boundary and final-label assessments were separate 240-case annotation tasks. The former included 51 cases (21.3\%) requiring interpretation beyond button text and 17 (7.1\%) lacking a stable privacy-reducing boundary. The latter comprised eligible controls with interpretable boundaries and sufficient client-visible evidence: 40 enforcing, 140 partially enforcing, and 60 non-enforcing. Semantically unresolved cases were ineligible for final-label assessment. Equal sample sizes do not establish whether the case sets overlapped; the confusion matrix evaluates label reliability rather than population prevalence.

\begin{table*}[t]
\caption{Final-label validation. Panel A shows the confusion matrix; Panel B reports per-class precision, recall, and F1. \protect\legendchip{hlvalid}{Blue} marks correct diagonal classifications in Panel A and F1 scores in Panel B.}
\label{tab:label_validation}
\centering
\setlength{\tabcolsep}{5pt}
\renewcommand{\arraystretch}{1.12}
\begin{tabular}{lccc}
\toprule

\rowcolor{softheader}
\multicolumn{4}{l}{\textbf{\textcolor{textdark}{Panel A. Confusion matrix}}} \\
\midrule
\textbf{Human label} & \textbf{Pred. enf.} & \textbf{Pred. partial} & \textbf{Pred. non-enf.} \\
\midrule
Enforcing & \hlvalid{34} & 6 & 0 \\
Partially enforcing & 4 & \hlvalid{127} & 9 \\
Non-enforcing & 0 & 9 & \hlvalid{51} \\

\addlinespace[0.6em]
\rowcolor{softheader}
\multicolumn{4}{l}{\textbf{\textcolor{textdark}{Panel B. Per-class validation metrics}}} \\
\midrule
\textbf{Label} & \textbf{Precision} & \textbf{Recall} & \textbf{F1} \\
\midrule
Enforcing & 0.89 & 0.85 & \hlvalid{0.87} \\
Partially enforcing & 0.89 & 0.91 & \hlvalid{0.90} \\
Non-enforcing & 0.85 & 0.85 & \hlvalid{0.85} \\
\bottomrule
\end{tabular}
\end{table*}

\section{Robustness Checks}
\label{app:robustness}

We tested whether the main result depends on a single request threshold, identifier heuristic, endpoint taxonomy, or crawl run. These checks are intended to stress the classification pipeline rather than to define alternative headline results. A robustness variant is therefore interpreted as supportive when the qualitative pattern remains stable: full enforcement remains a minority outcome, partial enforcement remains the dominant class, and label changes concentrate between adjacent categories rather than flipping directly between enforcing and non-enforcing. 

Table~\ref{tab:appendix_robustness_checks} summarizes the robustness variants.

\begin{table*}[t]
\caption{Robustness checks used to stress the final enforceability classification.}
\label{tab:appendix_robustness_checks}
\centering
\small
\setlength{\tabcolsep}{4pt}
\renewcommand{\arraystretch}{1.14}
\begin{tabular}{p{3.2cm}p{4.8cm}p{5.6cm}}
\toprule
\appendixtableheader
\textbf{Check} &
\textbf{What changed} &
\textbf{Interpretation} \\
\midrule

\textbf{Conservative request threshold} &
Required a larger reduction in requests before the change counted as evidence of enforcement. &
Tests whether results depend on crediting moderate request reductions. \\

\addlinespace
\appendixrow
\textbf{Liberal request threshold} &
Allowed smaller request-side reductions to count as evidence of improvement. &
Tests whether partial enforcement remains dominant even when more controls receive credit for request reduction. \\

\addlinespace
\textbf{Conservative identifier heuristic} &
Required stronger stability, identity-key, or revisit evidence before treating an artifact as continuity-supporting. &
Tests whether results depend on broad identifier classification. \\

\addlinespace
\appendixrow
\textbf{Conservative taxonomy} &
Removed mixed-purpose endpoints unless they co-occurred with identifier persistence, repeated post-activation activity, or revisit continuity. &
Tests whether results depend on classifying ambiguous analytics, telemetry, consent, or infrastructure endpoints as tracking-relevant. \\

\addlinespace
\textbf{Rerun subset} &
Repeated baseline and activated measurements on a stratified subset across control classes, providers, and labels. &
Tests sensitivity to crawl timing, asynchronous loading, A/B variation, and network instability. \\

\addlinespace
\appendixrow
\textbf{Evidence-family ablation} &
Removed timing, revisit, identifier, or other evidence families from final classification. &
Tests whether request reduction alone overstates enforceability. \\

\bottomrule
\end{tabular}
\end{table*}

Across variants, enforcing remained a minority outcome and partial enforcement remained dominant. Label changes concentrated between adjacent categories; direct enforcing-to-non-enforcing reversals were rare. These patterns support three ordered labels rather than a binary classification, particularly when the effects of activating a control are incomplete or delayed.

\end{document}